\documentclass[aps,twocolumn,nofootinbib,floatfix,longbibliography,showkeys,superscriptaddress]{revtex4-1}
\usepackage{graphicx}
\usepackage{amsmath,amssymb}
\usepackage{bm}
\usepackage{booktabs}
\usepackage{longtable}
\usepackage[colorlinks=true,linkcolor=blue,citecolor=blue,urlcolor=blue]{hyperref}
\usepackage{xcolor}
\usepackage{orcidlink}

\AtBeginDocument{\setcitestyle{numbers,square,comma}}

\newcommand{\um}{\,\ensuremath{\mu}m}
\newcommand{\FOM}{\mathrm{FOM}}
\newcommand{\FOMLSP}{\ensuremath{\mathrm{FOM}_{\mathrm{LSP}}}}
\newcommand{\FOMSPP}{\ensuremath{\mathrm{FOM}_{\mathrm{SPP}}}}
\newcommand{\QPA}{\ensuremath{Q_{\mathrm{PA}}}}
\newcommand{\lres}{\ensuremath{\lambda_{\mathrm{res}}}}

\begin{document}

\title{High-throughput First-principles Dielectric Function Screening and Device-level Electromagnetic Benchmarking of Binary Compounds for Infrared Plasmonics}


\author{Thien Duc Ngo\,\orcidlink{0000-0001-5123-9001}}

\affiliation{Research Center for Materials Nanoarchitectonics (MANA),
National Institute for Materials Science (NIMS),
1-1 Namiki, Tsukuba, Ibaraki 305-0044, Japan}

\affiliation{Department of Condensed Matter Physics,
Graduate School of Science, Hokkaido University,
Kita 10, Nishi 8, Kita-ku, Sapporo 060-0810, Japan}

\author{Tadaaki Nagao\,\orcidlink{0000-0002-6746-2686}}
\email{NAGAO.Tadaaki@nims.go.jp}

\affiliation{Research Center for Materials Nanoarchitectonics (MANA),
National Institute for Materials Science (NIMS),
1-1 Namiki, Tsukuba, Ibaraki 305-0044, Japan}

\affiliation{Department of Condensed Matter Physics,
Graduate School of Science, Hokkaido University,
Kita 10, Nishi 8, Kita-ku, Sapporo 060-0810, Japan}


\begin{abstract}
This article presents our extensive studies on the high-throughput screening of binary plasmonic materials covering 2094 different compounds and 6707 material-device pairs. This comprehensive work provides guidelines for the selection of appropriate materials for manufacturing high-performance infrared microdevices. Our approach involved a comprehensive assessment for infrared plasmonic materials through extensive first-principles calculations, followed by effective optimization and benchmarking of the electromagnetic performances of infrared devices. Dielectric functions and optical figure of merits of these binary compounds were systematically evaluated and collected to constitute an openly accessible large-scale database. The performance of different types of photothermal devices constructed from the candidate plasmonic compounds was then studied using our material-device co-optimization scheme. Our high-throughput examination revealed correlations between the materials' chemical nature, quality factors, as well as their device performance. The results will offer a powerful foundation for designing high-performance thermophotonic microdevices.
\end{abstract}


\maketitle

\section{Introduction}\label{sec:intro}

\begin{figure*}[t]
\centering
\includegraphics[width=0.9\textwidth]{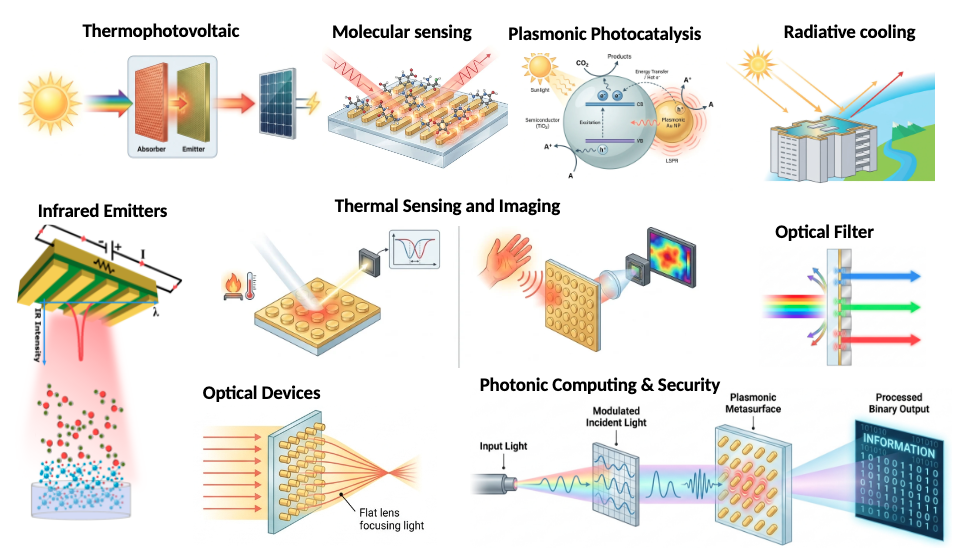}
\caption{Schematic illustration of representative thermophotonic applications, including thermophotovoltaic, molecular sensing, plasmonic photocatalysis, radiative cooling, thermal emitters, thermal sensing and imaging, optical filter, optical devices, and photonic computing and security.}
\label{fig:applications}
\end{figure*}

Thermophotonics (thermal photonics) is a rapidly emerging field that focuses on interactions between thermal radiation and photonic structures, materials, and devices and is evolving into diverse scientific and technological fields. By precisely manipulating light interactions at the nanoscale, next-generation thermophotonic devices have the potential to enable novel technologies and functionalities in various fields spanning both scientific and industrial domains, contributing to the low-carbon society and sustainable development goals. The potential applications of thermophotonics range from thermophotovoltaics (TPV), thermal sensing and imaging, photothermal therapy, photocatalysis, photonic computing and security, and infrared (IR) emitters as mentioned in Fig.~\ref{fig:applications}~\cite{Farooq2024,Hafiz2019,Han2021,Katre2024,LaPotin2022,Liu2008,Mittapally2023,Rakshit2023,Skinner2025,Vitiello2021,Yang2018}. IR emitters serve as efficient IR light sources for various industrial applications. Depending on the application, IR emitters can be designed for either broadband- or wavelength-selective emission. In this study, we mainly focus on the application of thermophotonics to wavelength-selective thermal emitters, in which thermophotonic devices are designed to operate at the desired wavelengths.

Elemental metals, especially coinage metals, have been the standard plasmonic materials for fabricating thermophotonic nano/microdevices. However, most elemental metals exhibit limitations such as thermal and chemical instability and low mechanical strength under harsh conditions (high temperatures and humid environments). Therefore, extensive searches thrusted along rational guidelines are essential for identifying plasmonic compounds with high photonic performance and robustness. Such efforts will advance thermophotonics research towards effective applications~\cite{West2010,Khurgin2017,Kumar2016,Blaber2010,Naik2013}. Before the era of supercomputers and high-throughput calculations, plasmonic materials beyond Au and Ag were selected from major industrial materials, such as Al, TiN, W, and Mo, based on empirical experience and limited-scale experimental trials and errors. The selection process is time-consuming and does not always guarantee the desired results. To overcome these problems and accelerate the search process to efficiently identify candidate materials, large-scale theoretical predictions of the optical properties of materials are strongly required. Recently, with the rapid development of modern supercomputers, their applications in computational quantum physics/chemistry and materials science have entered a new stage. In addition, supported by the advances in data science, numerous material databases have been constructed using first-principle Density Functional Theory (DFT) and high-throughput calculation methods, such as The NIMS Materials Database (MatNavi), Inorganic Materials Database (AtomWork-Adv)~\cite{Xu2011,NIMSAtomWork}, automatic FLOW for material discovery (AFLOWLIB)~\cite{Curtarolo2012}, materials project (MP)~\cite{Jain2013,Ong2013}, open quantum materials database (OQMD)~\cite{Saal2013,Kirklin2015}. These scientific databases serve as valuable data-mining and machine-learning (ML) repositories for generating big data, opening new opportunities for exploring novel functional materials. Based on these databases, numerous attempts have been made to identify new plasmonic functional materials~\cite{West2010,Kumar2016,Naik2013,Ngo2022,Ngo2020,Ngo2025}. Recently, there has been a growing trend in using artificial intelligence (AI) to optimize and uncover hidden structural parameters with the goal of enhancing microdevice performance~\cite{So2020}. However, these studies have focused only on limited materials with high figure of merit (FOMs) or using coinage metals for computational AI-based optimization. To engineer effective and practical thermophotonic devices, a deeper understanding of the ``material-device relationship'' in a broader context is strongly required. This means that thousands of candidate materials, as well as various specific device geometries, need to be considered.

To fill this gap, we selected binary metallic compounds for high-throughput DFT calculations and investigated the optical properties of thousands of candidate materials. The crystal structures and corresponding dielectric functions of more than 2000 compounds were systematically evaluated and selectively assembled in the Dielectric Function (permittivity) Database of 2094 plasmonic compounds. Subsequently, these selected compounds were used to construct 6707 thermophotonic microdevices, including perfect absorbers and thermal emitters. The materials were assessed based on their FOMs calculated using the predicted dielectric functions. Furthermore, the performance of the microdevices was evaluated using the quality factors associated with the absorptivity, resonant wavelength, and full-width at half-maximum (FWHM). A thermophotonic microdevice designed as a perfect absorber is based on surface plasmon polaritons (SPP), localized surface plasmons (LSP), or a combination of both. The relationship between the FOMs of binary compounds and the performance of thermophotonic microdevices was explored comprehensively in this study. Understanding this relationship will provide guidelines for selecting appropriate materials from a huge number of candidate materials, suitable for high-performance plasmonic converters, working at the desired wavelength regions.

The dielectric-function datasets underpinning this work are also being deposited in the open-access materials database~\cite{NgoNagaoMDR}. We hope that the connection between the widely accessible research resource and its underlying scientific framework described in this article offers a strong basis for future materials discovery and inventions in infrared nanophotonics.

\section{Computational Methods}\label{sec:methods}

\begin{figure*}[t]
\centering
\includegraphics[width=0.9\textwidth]{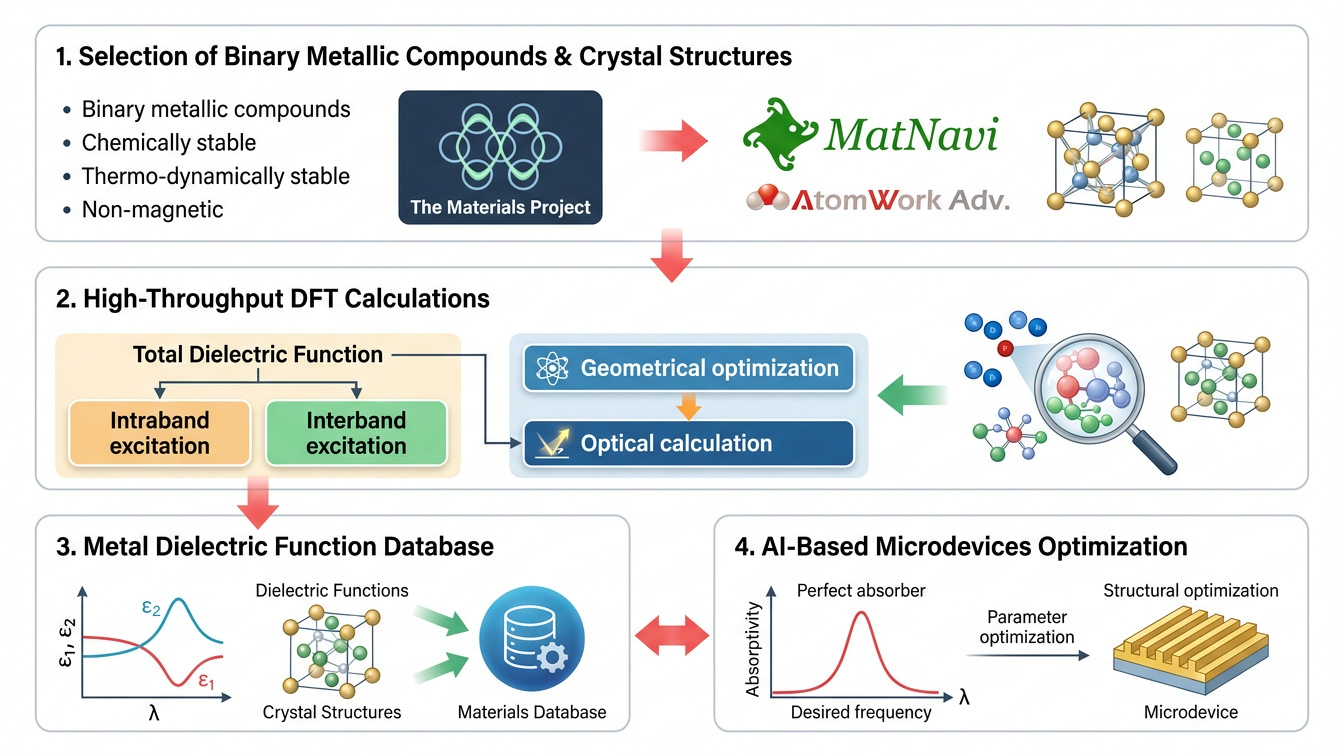}
\caption{Primary workflow based on four parts used to investigate the structure-property of binary plasmonic materials for thermophotonic microdevices by high-throughput DFT screening and Bayesian optimization for electromagnetic simulations.}
\label{fig:workflow}
\end{figure*}

The workflow displayed in Fig.~\ref{fig:workflow} outlines the four main components of the methodology of this study. The dataset from Inorganic Materials Database (AtomWork-Adv) (a database in the NIMS Materials Database (MatNavi)) and Materials Project provide crystal structures for high-throughput DFT electronic band structure calculations. The electronic transitions of the materials were simulated to obtain their dielectric functions. The crystal structures and the corresponding dielectric functions form the``Dielectric Functions of Binary Metallic Compounds (DFBMC) Database'' for binary plasmonic materials~\cite{NgoNagaoMDR}. Finally, the DFBMC Database was utilized to simulate the optical performance of the thermophotonic microdevices through the Electromagnetic Simulations. At this stage, the optical properties of the materials and the electromagnetic performance of the corresponding thermophotonic microdevices were closely examined by considering their quality factors associated with optical resonators and waveguides. Detailed methods for each component are discussed in the following sections.

\subsection{Target Dataset}\label{sec:dataset}

To speed up the search for binary metallic compounds, this study simultaneously utilizes two crystal databases: MatNavi's AtomWork-Adv and Materials Project. The chemical elements that constitute binary compounds can generally be categorized into three main groups: metals, metalloids, and nonmetals. To be considered as candidates, the compounds had to be suitable for experimental synthesis, with an emphasis on their real-world applications. In this context, compounds containing radioactive elements (Ac, Np, Pa, Pm, Pu, Th, and U) and RoHS elements (Cd, Hg, and Pb) were omitted~\cite{RoHS2011}. This study focuses on structures with up to 24 atoms per unit cell. This range includes the key low-energy structures for alloys based on BCC, FCC, and HCP lattices, which are commonly reported with 20--24 atoms per cell in the AFLOW~\cite{Curtarolo2012}. This threshold is strategically chosen as it makes experimental work easier, as materials with fewer atoms are simpler to deposit and control in the lab. Compounds with a formation energy higher than 0.15~eV were excluded due to their thermodynamic instability. The energy above hull is defined as the energy of a compound compared with the most stable linear combination of competing compounds. Candidates with an energy above hull exceeding 0.16~eV were also excluded from consideration~\cite{Lovvik2020}. Subsequently, based on the list of selected candidate materials, AtomWork-Adv will provide the material structures for the DFT calculations. We obtained more than 2000 compounds that exhibited successful numerical convergence during the relaxation stage and could potentially be synthesized via laboratory experiments or industrial processes.

\subsection{High-throughput DFT calculations and Materials Database}\label{sec:dft}

DFT calculations were conducted using the projector augmented-wave (PAW) method~\cite{Blochl1994} within the Vienna \textit{ab initio} Simulation Package (VASP) code~\cite{Kresse1996a,Kresse1996b}. The Perdew-Burke-Ernzerhof (PBE) functional within the framework of the generalized gradient approximation (GGA)~\cite{Perdew1996} was employed for the exchange-correlation potentials. A plane-wave energy cutoff of 520~eV was applied for all calculations. The lattice parameters were fully relaxed until the force tolerance was less than 0.005~eV/\AA. The geometry optimization was performed to obtain the final structures using a $k$-point density of 5000 KPPA ($k$-points per atom). For optical calculations, a significantly denser grid of 100000 KPPA and a smearing width of 0.1~eV was set to enhance the accuracy.

For compound materials with metallic character, the complex dielectric function is a combination of interband and intraband excitations, as shown in Eq.~\eqref{eq:eps}:
\begin{equation}
\varepsilon(\omega) = 1 - \frac{\omega_{p}^{2}}{\omega^{2} + i\gamma\omega} + \varepsilon_{\mathrm{inter}}(\omega).
\label{eq:eps}
\end{equation}
The frequency-dependent interband dielectric function ($\varepsilon_{\mathrm{inter}}$) is calculated based on the independent-particle approximation (IPA)~\cite{Gajdos2006}. The Drude expression in Eq.~\eqref{eq:eps} describes the intraband part, where $\omega_{p}$ (plasma frequency) and $\gamma$ (scattering rate) are crucial parameters. The plasma frequency ($\omega_{p}$) is derived from the band structure according to Eq.~\eqref{eq:wp}:
\begin{align}
\omega_{p}^{2}(\alpha,\beta) ={}& -\frac{4\pi e^{2}}{V}\sum_{n\mathbf{k}} 2\,\frac{\partial f(E_{n})}{\partial E_{n}}\nonumber\\
&\times\Big\langle e_{\alpha}\frac{\partial E_{n\mathbf{k}}}{\partial \mathbf{k}}\Big\rangle \Big\langle e_{\beta}\frac{\partial E_{n\mathbf{k}}}{\partial \mathbf{k}}\Big\rangle ,
\label{eq:wp}
\end{align}
where $e_{\alpha}$ and $e_{\beta}$ are the unit vectors in Cartesian space, $e$ is the electron charge, $V$ stands for the unit cell volume, $f$ indicates the occupation number for band $n$, and $E_{n\mathbf{k}}$ represents the energy of the $n$-th band at $\mathbf{k}$-points. Notably, the candidate materials encompass both cubic and non-cubic structures. In the case of noncubic structures, the plasma frequency significantly depends on the direction in Cartesian space. To compare the optical properties between cubic and non-cubic structures, the averaged plasma frequency defined as $\omega_{p,xyz}^{2} = \sqrt{(\omega_{p,xx}^{2} + \omega_{p,yy}^{2} + \omega_{p,zz}^{2})/3}$, is used as a representative value for calculating intraband excitation via Drude model. This treatment also corresponds to the experiments where films with polycrystalline nature is widely used.

Theoretically, the scattering rate ($\gamma$) represents all scattering mechanisms, such as electron-electron, electron-phonon, electron-impurity, etc. Various models, including first-principles~\cite{Giustino2007,Faghaninia2015} and empirical approaches~\cite{Durczewski2000,Filippetti2012,Filippetti2016}, have been employed to incorporate scattering mechanisms into DFT calculations for a limited number of materials. However, including all scattering mechanisms in the DFT high-throughput screening of thousands of different materials poses a significant challenge. For most metals, the experimental relaxation times fall within the range of $10^{-14}$ to $10^{-15}$~s~\cite{Ricci2017}, corresponding to a scattering rate range of 0.0658--0.6582~eV. Therefore, a scattering rate $\gamma = 0.1$~eV~\cite{West2010,Ngo2022}, equivalent to a constant relaxation time of 6.582~fs, was selected for the high-throughput process. This selection expands the wavelength region with high \FOMSPP{} falling onto the mid-IR region, and also widens the material space for discovering potential thermophotonic materials without missing them.

The high-throughput screening process was designed to automatically prepare the inputs and conduct DFT calculations using the following packages: Custodian and Pymatgen~\cite{Ong2013}, Atomic Simulation Environment (ASE)~\cite{Larsen2017}, and VASPKIT~\cite{Wang2021}. The calculation workflow, data storage, and data processing were designed using in-house code.

\subsection{Figure of merits (FOMs) of materials}\label{sec:fom}

The plasmonic performance of candidate materials can be assessed using two generic quality factors related to surface plasmon polaritons (SPP) and localized surface plasmons (LSP) phenomena. To distinguish the quality factors of the microdevices (\QPA), as discussed in the next section, we used the notion FOM to present the optical quality and performance of the materials. For the structures that support LSP resonances in plasmonic devices, such as nanoparticles, nanorods and nanoscale resonators, the \FOMLSP{} at a specific wavelength are suitably expressed as follows~\cite{Blaber2009}:
\begin{equation}
\FOMLSP(\lambda) = - \frac{\varepsilon_{1}(\lambda)}{\varepsilon_{2}(\lambda)} .
\label{eq:fomlsp}
\end{equation}
For the surface plasmon polariton (SPP)-based devices, that support the less localized modes, such as waveguides or absorber devices based on gratings or the longitudinal mode on a prolate ellipse or rods, the FOM is appropriately defined as~\cite{Barnes2006}:
\begin{equation}
\FOMSPP(\lambda) = \frac{\varepsilon_{1}^{2}(\lambda)}{\varepsilon_{2}(\lambda)} ,
\label{eq:fomspp}
\end{equation}
where $\varepsilon_{1}$ and $\varepsilon_{2}$ are the real and imaginary parts of the dielectric function, respectively.

Based on the FOMs, the performance of a plasmonic material can be evaluated independently or compared with that of other candidates by dimensionlessly integrating the FOM values within a specific wavelength range, that is defined as:
\begin{equation}
I_{\mathrm{FOM}} = \frac{\int_{\lambda_{1}}^{\lambda_{2}} \FOM(\lambda)\, d\lambda}{\lambda_{2} - \lambda_{1}} .
\label{eq:ifom}
\end{equation}
These FOMs of materials will be used to investigate their relationship with the performance of thermophotonic microdevices as described in the next section.

\subsection{Quality factors of the wavelength-selective perfect absorbers}\label{sec:qpa}

In this study, thermophotonic microdevices based on the candidate materials were designed to achieve wavelength-selective perfect absorbers (WSPA). The performance of a perfect absorber ($\QPA = \lres/\mathrm{FWHM}$) is determined by the full width at half maximum (FWHM) of the absorption peak profile and the resonant wavelength (\lres), as illustrated in Fig.~\ref{fig:qfactor}(a). During high-throughput optimization for perfect absorbers, absorptivity was obtained at the highest intensity but may not reach 100\%. Therefore, the absorptivity efficiency ($A$) was added to the conventional quality factor of a perfect absorber~\cite{Ngo2025}:
\begin{equation}
\QPA = A(\lres) \times \frac{\lres}{\mathrm{FWHM}} .
\label{eq:qpa}
\end{equation}
This quality factor was used to investigate its relationship with FOMs (\FOMLSP{} and \FOMSPP).

\subsection{Bayesian Optimization of Thermophotonic microdevices: Collection of use cases of each materials}\label{sec:bo}

\begin{figure*}[t]
\centering
\includegraphics[width=0.9\textwidth]{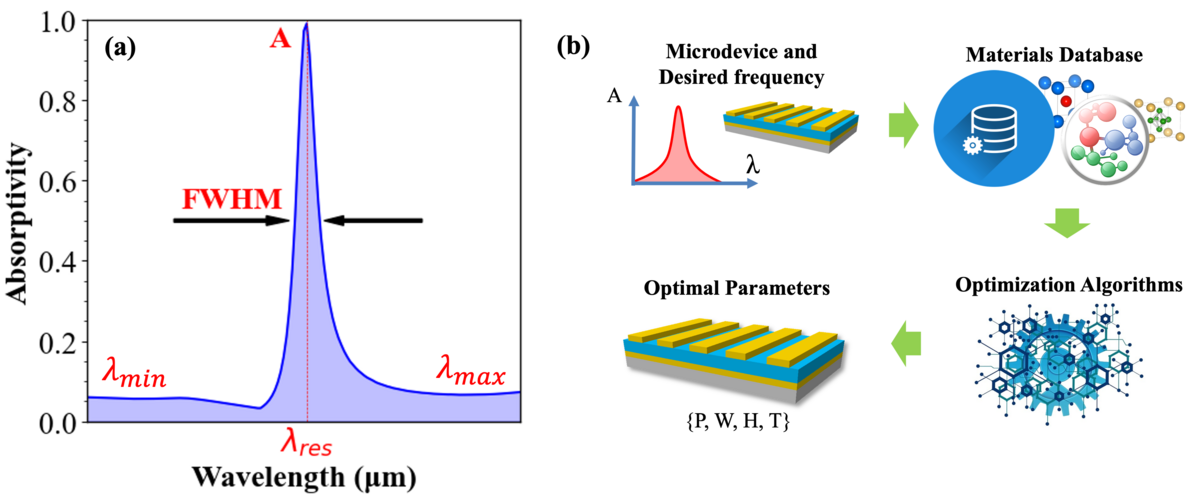}
\caption{(a) Absorptivity spectrum of a thermophotonic device (perfect absorber) showing the quality factor parameters, including absorptivity ($A$), full width at half maximum (FWHM), and resonant wavelength (\lres). (b) Flowchart of high-throughput microdevice optimization to study the structure-property relationship between materials and thermophotonic devices.}
\label{fig:qfactor}
\end{figure*}

A flowchart of the high-throughput microdevice optimization is shown in Fig.~\ref{fig:qfactor}(b), beginning with the determination of a desired frequency for IR applications. Candidate materials were selected based on their plasma frequency, as well as crossover frequency, which is the wavelength at which the material transitions from a dielectric to a metallic state. Once suitable materials are identified for specific wavelengths, material-device pairs are formed. A rigorous coupled-wave analysis (RCWA) by using the DiffractMOD package (Synopsys' RSoft Photonic Device Tools) was employed to solve Maxwell's equations to design thermophotonic microdevices (perfect IR absorbers). Instead of using an expensive computational grid search for structural parameters for thousands of material-device pairs in this study, Bayesian Optimization, a machine learning algorithm, was adopted to find the optimal parameters that maximize the performance of the device at a target wavelength. In addition, in this study we set the goal of a perfect absorber to achieve high wavelength-selectivity with a narrowband spectrum. Therefore, it is necessary to minimize the integration of background absorptivity over the wavelength spectrum. Overall, the multi-objective optimization is expressed as a scalar fitness function:
\begin{equation}
\mathrm{Fitness} = -\frac{A(\lres)}{\int_{\lambda_{\min}}^{\lambda_{\max}} A(\lambda)\, d\lambda} ,
\label{eq:fitness}
\end{equation}
where $A(\lambda)$ is the absorptivity spectrum as a function of wavelength, $\int_{\lambda_{\min}}^{\lambda_{\max}} A(\lambda)\, d\lambda$ is its numerical integration over the wavelength range of interest, as shown in Fig.~\ref{fig:qfactor}(a). This fitness score equation implies that Bayesian Optimization determines the highest absorptivity at the \lres{} and simultaneously minimizes the spectral background around the \lres. A high-throughput Bayesian Optimization of the microdevices was performed using our in-house code. A finite-difference time-domain (FDTD) simulation was also performed using the FullWAVE (Synopsys) package to study the electric field distributions in the microdevices.

\subsection{Evaluation Metrics}\label{sec:metrics}

To understand the relationship between the quality factor of the perfect absorber (\QPA) at the device level and the FOMs at the material level, we investigated their monotonic correlation across a large-scale dataset comprising 6707 material-device pairs. Specifically, we aimed to compare two distinct FOMs (\FOMLSP{} and \FOMSPP) to determine the stronger monotonic relationship with \QPA. Understanding this relationship is crucial for selecting the most suitable material descriptor for device optimization. Evaluating the correlation between \QPA{} and FOM can help prioritize the descriptors in material assessment for achieving high-performance thermophotonic microdevices. The evaluation metrics used to judge the monotonic relationship are Spearman's rank correlation (SRC)~\cite{Zwillinger2000}, Kendall's tau correlation (KTC)~\cite{Kendall1945}, and distance correlation (dCor)~\cite{Szekely2007}. The mathematical expressions for these metrics are provided in the Supporting Information. By analyzing these correlation metrics, it is possible to determine which FOM (\FOMLSP{} and \FOMSPP) exhibits a more consistent relationship with the \QPA{} on a large scale. A stronger correlation suggests that the corresponding FOM serves as a more effective material descriptor for predicting the device-level performance. This analysis provides a quantitative basis for selecting the most relevant FOM for material evaluation, ultimately aiding in rationally designing the high-performance thermophotonic microdevices.

\section{Results and Discussion}\label{sec:results}

\subsection{Distribution of candidate materials}\label{sec:distribution}

\begin{figure*}[t]
\centering
\includegraphics[width=0.9\textwidth]{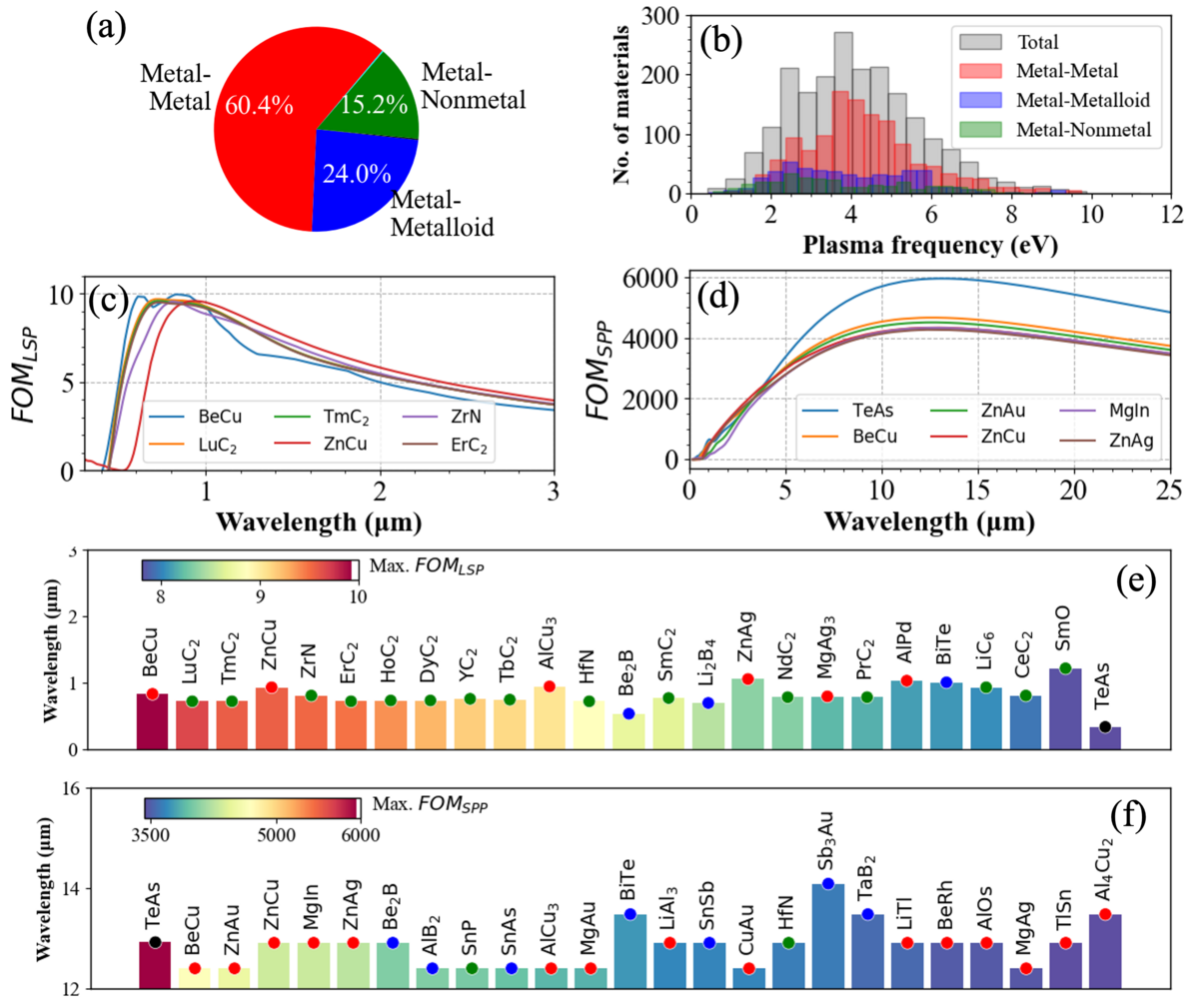}
\caption{(a) Distribution of chemical types of binary metallic compounds. (b) Distribution histogram of plasma frequency. (c) Six highest \FOMLSP{} materials. (d) Six highest \FOMSPP{} materials. (e) Top 25 candidates with the highest \FOMLSP s and their wavelengths at which the \FOMLSP{} reaches its maximum. (f) Top 25 candidates with the highest \FOMSPP{} and their wavelengths at which the \FOMSPP{} reaches its maximum. The colored dots on the top of each bar indicate the type of binary compound (red: metal-metal, blue: metal-metalloid, green: metal-nonmetal, black: metalloid-metalloid).}
\label{fig:distribution}
\end{figure*}

The chemical elements in binary compounds can generally be categorized into metals, metalloids, and nonmetals. As illustrated in Fig.~\ref{fig:distribution}(a), the metal-metal pair dominates the distribution of candidate materials. After excluding unpromising binary compounds consisting of two non-metal elements, we obtained 2094 compounds that exhibited successful numerical convergence during the relaxation stage which should be chemically stable and could potentially be synthesized experimentally in a laboratory.

In the IR region, the intraband part predominantly contributes to the total dielectric function. Consequently, the plasma frequency is a crucial parameter also in determining a candidate material, as shown in Eq.~\eqref{eq:eps}. Figure~\ref{fig:distribution}(b) shows the distribution of the plasma frequency values. Several metalloid-metalloid (SiTe$_2$, Si$_4$As$_8$, GeAs, TeAs) and metalloid-nonmetal (B$_{13}$C$_2$, Si$_4$P$_8$, GeP, Ge$_2$P$_6$) candidates were not visualized in Figs.~\ref{fig:distribution}(a) and \ref{fig:distribution}(b) due to the small number of these groups. The plasma frequency values spanned a broad range from 0.43 to 11.23~eV (Fig.~\ref{fig:distribution}(b)), with a mean value of 4.15~eV. In general, the plasma frequency of a material must be higher than the target frequency of the plasmonic device. For example, a perfect absorber aimed at 4.26\um{} (which is equivalent to a photon energy of 0.29~eV) requires that the plasma frequency of the material used in the microdevice be well above 0.29~eV. This criterion allows the selection of plasmonic compounds based on the target plasma frequency values.

Figures~\ref{fig:distribution}(c) and \ref{fig:distribution}(d) show six examples of the top materials with highest \FOMLSP{} and \FOMSPP{} values, respectively. The formula for \FOMLSP{} is defined in Eq.~\eqref{eq:fomlsp}. The bar plot in Fig.~\ref{fig:distribution}(e) shows the top 25 candidate materials with the highest \FOMLSP{} values. The bars are arranged from left to right in descending order based on the \FOMLSP{} values. The color of the bar plot indicates its maximum \FOMLSP{} value, as illustrated in the color bar. The bar height (0.7--1.4\um) represents the wavelength at which the \FOMLSP{} reaches its maximum value, which is mostly in the near-infrared region with a wavelength greater than 0.7\um. The colored dots on the top of each bar indicate the type of binary compound (red: metal-metal, blue: metal-metalloid, green: metal-nonmetal). Most of the top candidates are metal-metalloid compounds, and interestingly, the leading candidates belong to the lanthanides-C$_2$ families. It is also interesting to note that metal oxides like SmO is predicted to exhibit good plasmonic response in cubic $Fm\bar{3}m$ space group, but needs experimental confirmations. In the Supporting Information, we also nominated top 200 candidates and some materials like TeAs, SmS, SmB$_6$, SmSe, SmTe, and Ag$_2$F are listed, which need re-confirmation of experimental conditions such as temperatures, pressures, and their metallic conductivities. Also materials such as GeP, SnP, InTe, will be considered to be plasmonic at specific pressure, temperatures, or doped. Some of the metastable or convertible materials in the list of top 200 can be adopted effectively for constituting reconfigurable metamaterials enabling dynamic, in situ control of IR light. LSP resonators made of these materials exhibit strong polarization when surface electromagnetic (EM) waves form standing waves on finite-size plasmonic resonators. A colossal resonant polarization is generated when the frequency of the EM wave approaches the frequency of the surface plasmon, which in most cases is around half of the plasma frequencies of the bulk compounds (average bulk value is 4.15~eV as mentioned above). This implies that very strong resonant polarizations can be generated in the 1--2~eV frequency region on the surfaces of these materials. However, as the generation of these surface EM waves and the associated collective oscillation of electrons are triggered by the excitation of surface plasmons, the inherent damping due to electronic correlation effects becomes more pronounced. This phenomenon is known as Landau damping, and the EM waves are more likely to diminish. Above the surface plasma frequency (approximately 1~eV), the \FOMLSP{} rapidly decreases for most of the materials. This explains why most of the compounds have a maximum \FOMLSP{} in the near-infrared region, as shown in Fig.~\ref{fig:distribution}(e).

In Fig.~\ref{fig:distribution}(f), the top 25 candidate materials with the highest \FOMSPP{} are shown. The wavelength at which these materials reached their highest \FOMSPP{} was mostly in the middle IR region (8--15\um). Because this \FOMSPP{} can be considered as a performance indicator for applications in plasmonic waveguides, grating-based wavelength selectors, and narrowband photothermal converters based on the Wood's anomaly effect, the photonic nature of polaritonic excitation, rather than its collective plasmonic nature plays a more significant role in these devices. Therefore, the characteristics in the lower-energy polaritonic dispersion curve, rather than the higher part close to the surface plasmon frequency, contribute more to the \FOMSPP{} value. This suggests that the effect of electronic damping is minor, as they are far from Landau damping regime, and the most effective frequency for \FOMSPP{} is also significantly lower than that for \FOMLSP. For \FOMSPP, the majority of the top candidates were metal-metal compounds. It should be noted that the materials such as SnP, GeP, GeAs, and InSb are also listed, which are the metastable conductive phases different from the commonly known semiconducting ones. It is emphasized that under specific synthesis conditions, these compounds stabilize into metastable polymorphs that exhibit metallic-like conductivity.

In particular, NiAl, LaB$_6$, and CeB$_6$ are nominated in the top 200 compounds with the highest FOMs, as shown in the Supporting Information. These heat resistant materials have been investigated~\cite{Ngo2022,Ngo2025,RuizPerona2025a,RuizPerona2025b,Tran2022,Tran2021,Sugavaneshwar2022} and selected to demonstrate thermophotonic microdevices operating at high temperatures, suggesting that the high-throughput screening can effectively identify materials with the most suitable properties from a wide range of potential materials. The screening process can be effectively extended to other physical properties, such as hardness and melting temperature when we combine with harmonic and unharmonic phonon calculations. In this way, the search can be aligned with many specific applications and operating environments of the microdevices. To investigate how the material properties influence the performances of thermophotonic microdevices, we conducted a systematic high-throughput examination as follows.

\subsection{The structure-property relationship between materials and thermophotonic microdevices}\label{sec:structure}

To evaluate the performance of thermophotonic microdevices composed of candidate materials, we designed various microdevices that function as perfect absorbers. In conjunction with the microdevice, each candidate material forms material-device pairs. This study aims to assess the influence of materials, represented by their FOMs, including \FOMSPP{} and \FOMLSP, on the performance of microdevices on a large scale. The resonant wavelengths of the microdevice are selected from widely separated wavelength regions in the mid-IR: 4.26\um, 7.5\um, and 15\um. These wavelengths correspond to the absorption bands of CO$_2$ molecules and are well-suited for CO$_2$ gas detection. The 7.5\um{} resonant wavelength corresponds well to the absorption of SO$_2$ molecule and also fall on to the fingerprint region of the vibrations of organic- and bio-molecules.

\begin{figure*}[!t]
\centering
\includegraphics[width=0.9\textwidth]{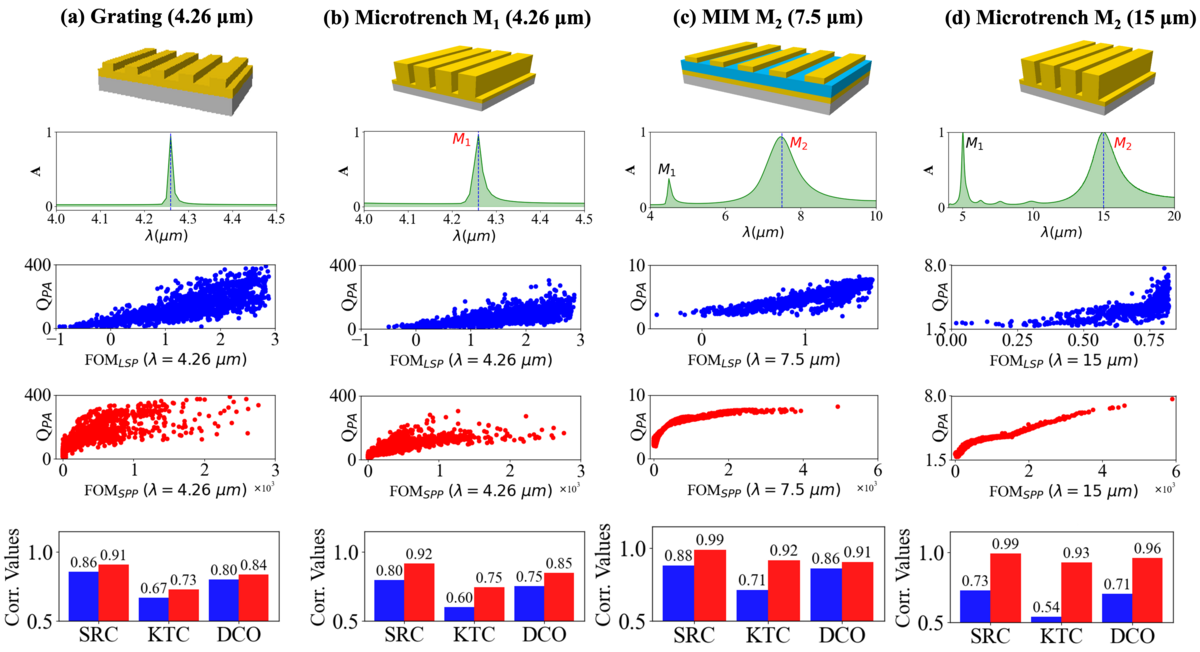}
\caption{3D model of the microdevices, absorptivity spectra with target wavelengths of 4.26, 7.5, and 15\um, and the correlations between FOMs (\FOMLSP, \FOMSPP) and \QPA.}
\label{fig:microdevices}
\end{figure*}

Figures~\ref{fig:microdevices}(a)--\ref{fig:microdevices}(d) show the 3D schematic model of the microdevices, which includes grating, microtrench, and metal-insulator-metal (MIM) stripe. Each structure exhibits different physical properties, including SPP and LSP characteristics, necessitating a comprehensive investigation of the structure-property relationship and its impact on thermophotonic performance. Bayesian Optimization is used to determine the optimal parameters of each microdevice, constructed from thousands of material-device pairs (6707 pairs) that maximize absorptivity at a target wavelength. In this large-scale investigation, we used three resonant wavelengths (4.26, 7.5, and 15\um) for each microdevice type. In all structures, a metallic mirror with a thickness of 0.2\um{} is incorporated at the bottom to prevent the transmission of the infrared light through the microdevices, enhancing the absorptivity of a perfect absorber. The technical details of the microdevices are as follows.

\textbf{Grating}: The grating structure (Fig.~\ref{fig:microdevices}(a)) is commonly associated with SPP because of its periodicity, which enables phase matching for SPP excitation. Owing to the interplay between diffraction and plasmonic effects, gratings can facilitate the coupling of incident light with SPP excitation, making them valuable for light-to-heat converter applications. The structural parameters for the Bayesian Optimization (BO) are periodicity ($P$), width ($W$), and height ($H$).

\textbf{Microtrench}: The microtrench was constructed using the candidate materials on a silicon substrate. Compared to a grating, the microtrench's absorptivity peaks may occur with dual modes, defined as $M_1$ (4.26\um, Fig.~\ref{fig:microdevices}(b)) and $M_2$ (15\um, Fig.~\ref{fig:microdevices}(d)). The resonant mode $M_1$ typically results from SPP coupling overlapped with the third-order mode of the LSP. The resonant mode $M_2$ originates from the fundamental LSP mode, and a deep trench can strongly confine light and support mid-IR LSP resonance. The structural parameters for BO are periodicity ($P$), width ($W$), and trench height ($H$).

\textbf{MIM Stripe}: The MIM stripe array was configured by adding an insulator layer (e.g., Al$_2$O$_3$) between the metallic mirror and the stripe array (Fig.~\ref{fig:microdevices}(c)). While the microtrench configuration exhibits dual-band absorptivity peaks when the trench is sufficiently deep, the MIM array does not need deep stripes to achieve dual-band peaks, owing to the LSP resonance from the stripes on the insulator layer. The structural parameters included periodicity ($P$), stripe width ($W$), thickness of the Al$_2$O$_3$ layer ($T$), and stripe height ($H$). This design aims to optimize the absorptivity peak at 7.5\um, corresponding to the resonant mode of $M_2$ (LSP mode).

In Fig.~\ref{fig:microdevices}, under each 3D schematic model are the analyzed results of the optimization process, including two scatter plots showing the relationship between \QPA{} and FOMs, and a bar plot comparing each evaluation metric. In the analyzed graphs, blue denotes the \FOMLSP-related results, while red represents the \FOMSPP-related results. The $x$-axis in the scatter plot represents the FOM values of materials at specific wavelengths (4.26, 7.5, and 15\um). The $y$-axis, \QPA, is the quality factor of the micro-patterned device as defined in Eq.~\eqref{eq:qpa}. The evaluation metrics used were SRC, KTC, and dCor. By visualization, both FOMs show monotonic relationships with \QPA. This means that a better FOM of the material at a specific wavelength offers better performance of a perfect absorber at the corresponding resonant wavelength, indicating that materials with higher FOMs generally exhibit better \QPA{} performances in microdevices. Details of the comparison are shown in the bar plots in Fig.~\ref{fig:microdevices}, highlighting the respective physical mechanisms in different types of microdevices designed as perfect absorbers. It is well-known that \FOMLSP{} acts as a descriptor for LSP-based microdevices (MIM $M_2$ at 7\um, MIM $M_2$ at 15\um) and \FOMSPP{} acts as a descriptor for SPP-based microdevices (grating at 4.26\um, microtrench $M_1$ at 4.26\um). However, the evaluation metrics indicated that the monotonic relationship of the \FOMSPP-\QPA{} pair had a slightly higher score than that of the \FOMLSP-\QPA{} pair. This finding can be a useful information for selecting appropriate device design depending on the corresponding physical phenomena and the use cases of the devices. Despite the differences across microdevice types, the statistical evaluation metrics consistently show that \FOMSPP{} exhibits a stronger correlation with \QPA{} than \FOMLSP{} in almost all cases. This suggests that the SPP-based devices and their \FOMSPP{} serves as a more quantitative material descriptor for predicting and optimizing the performance of thermophotonic microdevices, especially for the uses in narrowband devices.

\subsection{Proposed materials and thermophotonic microstructures for practical IR applications}\label{sec:proposed}

In this section, the narrowband microdevices for infrared perfect absorbers were designed at different target resonant wavelengths. The interested wavelength regions are 1--3\um, 3--5\um, and 5--8\um. Based on the evaluation metrics of \FOMLSP{} and \FOMSPP, we concluded that \FOMSPP{} is a more dependable metric than \FOMLSP{} in determining suitable candidate materials, as discussed in the previous section. By integrating the \FOMSPP{} within the selected wavelength range (as shown in Eq.~\eqref{eq:ifom}), ZnCu, which crystallized in a cubic system with space group \#221 ($Pm\bar{3}m$) is nominated as promising candidate materials, together with BeCu, ZnAu, MgIn, ZnAg, AlCu$_3$, and TeAs. In the next section, we scrutinized one of this candidate materials for substantial IR applications.

\begin{figure*}[t]
\centering
\includegraphics[width=0.9\textwidth]{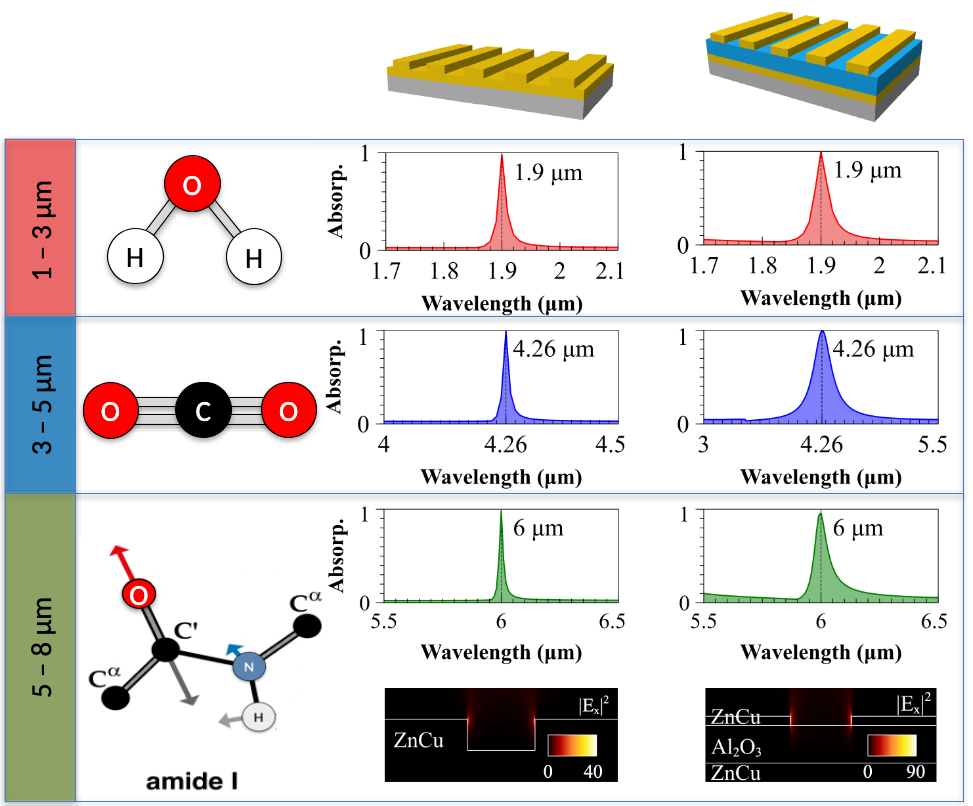}
\caption{Thermophotonic microdevices optimized at typical different target resonant wavelengths of water, CO$_2$, and amide I.}
\label{fig:proposed}
\end{figure*}

The selected thermophotonic microdevices, gratings, and metal (insulator) metal stripes were optimized to target the vibrational wavelengths of water, CO$_2$, and amide-I. In the grating configuration (Fig.~\ref{fig:proposed}), a candidate material was used to form a grating on the top layer of the microdevice. The top stripe array and bottom metallic mirror were both fabricated using one of the selected candidate material above, ZnCu. An insulating layer of Al$_2$O$_3$ was placed between the metallic mirror and the stripe array. In the wavelength region of 1--3\um, the resonant absorption wavelength was selected at 1.9\um, corresponding to the combination band of water (O-H stretching and scissors vibrational modes), making the microdevice a potential near-IR sensor for water molecules. In the region of 3--5\um, a resonant absorption wavelength of 4.26\um{} for CO$_2$ asymmetric stretching vibration was selected targeting CO$_2$ gas sensor applications. In the region of 5--8\um, we set the targeted wavelength at 6\um, corresponding to the vibrational frequency of Amide-I band. The electric field distribution shows a strong near-field intensity enhancement at the edges of the grating and stripe, indicating its suitability also for biomolecular sensors and surface-enhanced infrared absorption (SEIRA) applications for clinical diagnosis~\cite{Neubrech2008,Enders2011,Hoang2013,Chen2015,Chen2017}.

It should be noted that, the flexible choice of microstructure design is possible depending on the application requirements, and by optimizing the structural parameters of the microdevices, the resonant wavelengths can be continuously tuned to cover the wide range of absorption bands of various molecules in the IR region. Additionally, for example, grating structures exhibit angle-dependent resonance, making them suitable for applications where the directivity in the IR sensing or thermal emission is required, such as high-precision laboratory photodetectors for collimated thermal rays or LiDAR applications using infrared beams. In contrast, MIM stripes offer angle-independent properties, ensuring stable performance for broadband and omnidirectional sensing, as well as for planar IR heater with large emission angles.

Finally, for operation in air at elevated temperatures, the optical screening should be complemented by an assessment of oxidation resistance, since a high melting point alone does not ensure the preservation of plasmonic properties. Among the compounds listed in the Supporting Information, NiAl provides an established reference for alumina-forming materials, while AlPt and CoSi$_2$ merit particular attention as additional candidates. Sputtered AlPt-based coatings on $\gamma$-TiAl have demonstrated lifetimes of at least 1500 one-hour cycles at 900 and 1000~$^\circ$C in air, associated with the formation of a protective alumina scale~\cite{EbachStahl2019}. CoSi$_2$ forms a protective silica scale through selective oxidation of silicon, including after exposure to air at 1100~$^\circ$C for 100~h~\cite{Kurokawa2007}. These findings positively support further investigation of these compounds for oxidation-resistant infrared structures, although the reported coating and bulk results do not directly establish the stability of the crystalline phases and microdevice geometries considered here. AlRu is another candidate whose oxidation resistance depends strongly on microstructure and temperature; protective behavior reported near 1000~$^\circ$C should not be extrapolated to 1300~$^\circ$C, where non-protective oxidation has been observed for binary AlRu~\cite{Cao2007,Yu2026}. CrN exhibits diffusion-controlled oxidation through a Cr$_2$O$_3$ scale, making its suitability dependent on surface oxide growth~\cite{Ichimura1994}. TiN, ZrN, and HfN should likewise be considered together with oxidation-protection strategies using Al$_2$O$_3$ coatings as they will be readily oxidized around 500~$^\circ$C although their bulk melting points are around 3000~$^\circ$C~\cite{Lyu2025}. LaB$_6$ and CeB$_6$ remain relevant refractory candidates, but their oxidation in air requires explicit consideration; oxidation of bulk single crystals has been reported to begin at approximately 740--760~$^\circ$C~\cite{Okada1982}. Accordingly, these materials constitute candidates for application-specific validation rather than an established air-stable materials set. Such validation should address phase retention, surface oxide growth, and the preservation of the infrared dielectric response and resonance characteristics under the intended operating conditions.

\section{Conclusions}\label{sec:conclusions}

This study demonstrates an effective high-throughput search for binary functional plasmonic materials and reveals their correlation with the performance of thermophotonic microdevices. The high-throughput screening can effectively identify materials with the most suitable optical properties from a wide range of potential materials. The relationship between the quality factors of the materials and the performance of thermophotonic microdevices was explored on a large scale. In particular, the material quality factor \FOMSPP{} proved to be a more dependable material descriptor for predicting and optimizing the performance of narrowband infrared microdevices. Consequently, thermophotonic microdevices using materials with higher \FOMSPP{} and SPP-based resonances exhibit better performance. The strategic approach developed in this study ensures that the selected materials possess advantageous properties such as high spectral selectivity as well as high absorbance/emittance. This approach can be extended to examine other properties also, such as hardness and melting temperature, to meet the specific requirements for various thermophotonic microdevices in designated operational environments.

\begin{acknowledgments}
This study was supported by Grant-in-Aid for Utilizing \textit{Research Data Express (RDE)} at National Institute for Materials Science (NIMS). The materials database was collected using the \textit{AtomWork-Adv} provided by the \textit{Materials Data Platform (MDPF)} of NIMS. The DFT calculations in this study were performed using the Numerical Materials Simulator at NIMS.
\end{acknowledgments}

\bibliography{refs}

\onecolumngrid
\clearpage
\section*{Supporting Information}

\subsection*{S1. Evaluation Metrics}

\textbf{Spearman's Rank Correlation (SRC).} The Spearman's rank correlation coefficient quantifies the strength and direction of the monotonic relationship between \QPA{} and FOM and is calculated by:
\[
\rho = 1 - \frac{6\sum d_{i}^{2}}{N(N^{2} - 1)} ,
\]
where $N$ is the number of material-device pairs, and $d_{i} = \mathrm{rank}(X_{i}) - \mathrm{rank}(Y_{i})$ is the difference between the ranks of \QPA{} ($X_{i}$) and FOM ($Y_{i}$) for the $i$-th pair. The Spearman's rank correlation coefficient refers to the rank assigned to each value in a dataset when the values are sorted in ascending order. Instead of using the actual numerical values of \QPA{} and FOM, Spearman's method converts them into ranks and calculates the correlation between these ranked values. A higher absolute $\rho$ value (closer to 1) indicates a strong monotonic relationship, while a value near zero suggests a weak or no correlation.

\medskip
\textbf{Kendall's Tau Correlation (KTC).} Kendall's tau correlation measures the ordinal association between the \QPA{} and FOM by evaluating the consistency of their relative ordering. It is defined as:
\[
\tau = \frac{C - D}{0.5\,n(n - 1)} ,
\]
where $C$ is the number of concordant pairs (where \QPA{} and FOM increase or decrease together), and $D$ is the number of discordant pairs (where \QPA{} and FOM exhibit opposite trends). A larger $\tau$ value indicates a stronger monotonic correlation.

\medskip
\textbf{Distance Correlation (dCor).} Distance correlation evaluates both linear and non-linear dependencies between \QPA{} and FOM by analyzing pairwise distances between data points. It is defined as:
\[
R_{n}^{2}(X, Y) = \frac{V_{n}^{2}(X, Y)}{\sqrt{V_{n}^{2}(X, X)\,V_{n}^{2}(Y, Y)}} ,
\]
where $V_{n}^{2}(X, Y)$ represents the sample distance covariance between \QPA{} ($X$) and FOM ($Y$), and $V_{n}^{2}(X, X)$ and $V_{n}^{2}(Y, Y)$ are their respective distance variances. Unlike rank-based metrics, dCor measures how spatial clustering in \QPA{} corresponds to clustering in FOM, capturing complex non-monotonic relationships (such as parabolic or periodic trends) without assuming a directional pattern. The value of dCor ranges strictly from 0 to 1, where 0 indicates statistical independence and a value near 1 signifies a powerful dependent relationship.

\subsection*{S2. The top 200 candidates with the highest \FOMLSP}

The database containing 2,094 materials is stored in the NIMS Materials Data Repository (MDR): \url{https://doi.org/10.48505/nims.8629}. The DOI for each material can be accessed via its full URL, as shown in the example: \url{https://doi.org/10.48505/nims.7073}

\medskip
{\small
\setlength{\tabcolsep}{6pt}
\renewcommand{\arraystretch}{0.95}
\begin{longtable}{| c | c | l | l | c | c | c |}
\hline
No. & \shortstack[c]{AtomWork-Adv\\Material ID} & Material & Space group & Max.\ $\mathrm{FOM}_{\mathrm{LSP}}$ & \shortstack[c]{Wavelength\\at Max. (\um)} & \shortstack[c]{DOI\\(NIMS MDR)} \\ \hline
\endfirsthead
\hline
No. & \shortstack[c]{AtomWork-Adv\\Material ID} & Material & Space group & Max.\ $\mathrm{FOM}_{\mathrm{LSP}}$ & \shortstack[c]{Wavelength\\at Max. (\um)} & \shortstack[c]{DOI\\(NIMS MDR)} \\ \hline
\endhead
\hline
\endfoot
\hline
\endlastfoot
1 & 4295425201 & BeCu & $Pm\bar{3}m$ & 9.94 & 0.83 & nims.7073 \\
2 & 4295497540 & LuC$_{2}$ & $I4/mmm$ & 9.68 & 0.72 & nims.7167 \\
3 & 4295493210 & TmC$_{2}$ & $I4/mmm$ & 9.58 & 0.72 & nims.7172 \\
4 & 4296928516 & ZnCu & $Pm\bar{3}m$ & 9.57 & 0.93 & nims.7314 \\
5 & 4296682381 & ZrN & $Fm\bar{3}m$ & 9.53 & 0.81 & nims.8004 \\
6 & 4295218731 & ErC$_{2}$ & $I4/mmm$ & 9.49 & 0.72 & nims.7164 \\
7 & 4295509453 & HoC$_{2}$ & $I4/mmm$ & 9.39 & 0.73 & nims.7165 \\
8 & 4295345339 & DyC$_{2}$ & $I4/mmm$ & 9.26 & 0.73 & nims.7163 \\
9 & 4295493688 & YC$_{2}$ & $I4/mmm$ & 9.16 & 0.76 & nims.7173 \\
10 & 4295497517 & TbC$_{2}$ & $I4/mmm$ & 9.11 & 0.75 & nims.7171 \\
11 & 4295514199 & AlCu$_{3}$ & $Fm\bar{3}m$ & 9.05 & 0.94 & nims.6618 \\
12 & 4296183120 & HfN & $Fm\bar{3}m$ & 8.86 & 0.72 & nims.7654 \\
13 & 4295421158 & Be$_{2}$B & $Fm\bar{3}m$ & 8.69 & 0.53 & nims.6926 \\
14 & 4295492689 & SmC$_{2}$ & $I4/mmm$ & 8.65 & 0.77 & nims.7170 \\
15 & 4296899780 & Li$_{2}$B$_{4}$ & $P6_{3}/mmc$ & 8.49 & 0.70 & nims.6930 \\
16 & 4295495984 & ZnAg & $Pm\bar{3}m$ & 8.35 & 1.06 & nims.6563 \\
17 & 4295425579 & NdC$_{2}$ & $I4/mmm$ & 8.34 & 0.78 & nims.7168 \\
18 & 4295502469 & MgAg$_{3}$ & $Pm\bar{3}m$ & 8.20 & 0.80 & nims.6592 \\
19 & 4295423875 & PrC$_{2}$ & $I4/mmm$ & 8.16 & 0.78 & nims.7169 \\
20 & 4295499326 & AlPd & $Pm\bar{3}m$ & 8.10 & 1.03 & nims.6639 \\
21 & 4295502119 & BiTe & $Fm\bar{3}m$ & 8.07 & 1.01 & nims.7125 \\
22 & 4295344948 & LiC$_{6}$ & $P6/mmm$ & 8.04 & 0.93 & nims.7192 \\
23 & 4295219328 & CeC$_{2}$ & $I4/mmm$ & 7.96 & 0.81 & nims.7160 \\
24 & 4295498167 & SmO & $Fm\bar{3}m$ & 7.83 & 1.22 & nims.8147 \\
25 & 4296572924 & TeAs & $Fm\bar{3}m$ & 7.80 & 0.34 & nims.6778 \\
26 & 4296268650 & PrO & $Fm\bar{3}m$ & 7.33 & 1.29 & nims.8145 \\
27 & 4295423714 & CeO & $Fm\bar{3}m$ & 7.23 & 1.32 & nims.7235 \\
28 & 4295501193 & Re$_{4}$O$_{12}$ & $Im\bar{3}$ & 6.99 & 1.03 & nims.8165 \\
29 & 4296107469 & AlB$_{2}$ & $P6/mmm$ & 6.87 & 1.12 & nims.6616 \\
30 & 4295425560 & LiTl & $Pm\bar{3}m$ & 6.79 & 0.53 & nims.7897 \\
31 & 4296277635 & LuH$_{2}$ & $Fm\bar{3}m$ & 6.66 & 1.28 & nims.7637 \\
32 & 4295423254 & TmH$_{2}$ & $Fm\bar{3}m$ & 6.42 & 1.33 & nims.7645 \\
33 & 4296267685 & ErH$_{2}$ & $Fm\bar{3}m$ & 6.28 & 1.35 & nims.7407 \\
34 & 4296237934 & HoH$_{2}$ & $Fm\bar{3}m$ & 6.14 & 1.38 & nims.7635 \\
35 & 4295345309 & PrS & $Fm\bar{3}m$ & 6.12 & 1.07 & nims.8283 \\
36 & 4295492977 & NdS & $Fm\bar{3}m$ & 6.10 & 1.09 & nims.8065 \\
37 & 4295509024 & Ag$_{2}$F & $P\bar{3}m1$ & 6.10 & 1.39 & nims.6570 \\
38 & 4295419989 & AlOs & $Pm\bar{3}m$ & 6.09 & 1.11 & nims.6637 \\
39 & 4296499862 & LiC$_{12}$ & $P6/mmm$ & 6.03 & 1.25 & nims.7142 \\
40 & 4296933201 & LiBi & $P4/mmm$ & 6.02 & 0.73 & nims.7107 \\
41 & 4295493867 & SmS & $Fm\bar{3}m$ & 5.99 & 1.11 & nims.8434 \\
42 & 4295497834 & DyH$_{2}$ & $Fm\bar{3}m$ & 5.98 & 1.42 & nims.7359 \\
43 & 4295420498 & SnP & $Fm\bar{3}m$ & 5.90 & 1.54 & nims.8190 \\
44 & 4296808371 & YH$_{2}$ & $Fm\bar{3}m$ & 5.86 & 1.45 & nims.7647 \\
45 & 4295423253 & TbH$_{2}$ & $Fm\bar{3}m$ & 5.82 & 1.45 & nims.7643 \\
46 & 4295228064 & YS & $Fm\bar{3}m$ & 5.81 & 1.08 & nims.8443 \\
47 & 4295419675 & Mg$_{4}$Al$_{8}$ & $I4_{1}/amd$ & 5.80 & 0.21 & nims.6676 \\
48 & 4295498504 & TbS & $Fm\bar{3}m$ & 5.79 & 1.35 & nims.8435 \\
49 & 4295499222 & AlRu & $Pm\bar{3}m$ & 5.77 & 1.18 & nims.6654 \\
50 & 4296915579 & DyS & $Fm\bar{3}m$ & 5.73 & 1.38 & nims.7377 \\
51 & 4295496758 & ScS & $Fm\bar{3}m$ & 5.70 & 1.34 & nims.8433 \\
52 & 4296687155 & MgB$_{2}$ & $P6/mmm$ & 5.68 & 1.38 & nims.6957 \\
53 & 4296218763 & GeP & $I4mm$ & 5.67 & 1.56 & nims.7574 \\
54 & 4295500715 & HoS & $Fm\bar{3}m$ & 5.67 & 1.39 & nims.7710 \\
55 & 4295493678 & ErS & $Fm\bar{3}m$ & 5.59 & 1.39 & nims.7425 \\
56 & 4296194115 & InTe & $Fm\bar{3}m$ & 5.58 & 1.56 & nims.7759 \\
57 & 4296933206 & NaBi & $P4/mmm$ & 5.55 & 1.23 & nims.7109 \\
58 & 4295518380 & Tm$_{2}$S$_{4}$ & $P4/nmm$ & 5.53 & 1.33 & nims.8449 \\
59 & 4295493893 & Er$_{2}$S$_{4}$ & $P4/nmm$ & 5.53 & 1.35 & nims.7426 \\
60 & 4296195582 & TmS & $Fm\bar{3}m$ & 5.52 & 1.39 & nims.8439 \\
61 & 4295493895 & Lu$_{2}$S$_{4}$ & $P4/nmm$ & 5.51 & 1.30 & nims.7923 \\
62 & 4295493910 & Dy$_{2}$S$_{4}$ & $P4/nmm$ & 5.51 & 1.39 & nims.7378 \\
63 & 4295498498 & Tb$_{2}$S$_{4}$ & $P2_{1}/m$ & 5.48 & 1.40 & nims.8447 \\
64 & 4295419931 & Ta$_{2}$O$_{4}$ & $P4_{2}/mnm$ & 5.48 & 1.38 & nims.8163 \\
65 & 4296200679 & CuAu & $P4/mmm$ & 5.39 & 1.19 & nims.6811 \\
66 & 4296891138 & SmH$_{2}$ & $Fm\bar{3}m$ & 5.38 & 1.58 & nims.7642 \\
67 & 4296785290 & LuS & $Fm\bar{3}m$ & 5.34 & 1.42 & nims.7922 \\
68 & 4295420489 & Lu$_{2}$Se$_{4}$ & $P4/nmm$ & 5.28 & 1.43 & nims.7926 \\
69 & 4295420490 & Yb$_{2}$Se$_{4}$ & $P4/nmm$ & 5.27 & 1.43 & nims.8495 \\
70 & 4295493050 & PrSe & $Fm\bar{3}m$ & 5.26 & 1.33 & nims.8286 \\
71 & 4295420488 & Tm$_{2}$Se$_{4}$ & $P4/nmm$ & 5.25 & 1.43 & nims.8494 \\
72 & 4296319075 & GaNi & $Pm\bar{3}m$ & 5.24 & 1.60 & nims.7476 \\
73 & 4296217334 & AlNi & $Pm\bar{3}m$ & 5.23 & 1.43 & nims.6636 \\
74 & 4295278464 & NdSe & $Fm\bar{3}m$ & 5.21 & 1.30 & nims.8069 \\
75 & 4296219476 & Nd$_{2}$S$_{4}$ & $P4/nmm$ & 5.21 & 1.54 & nims.8066 \\
76 & 4295420573 & Dy$_{2}$Se$_{4}$ & $P4/nmm$ & 5.20 & 1.48 & nims.7381 \\
77 & 4295425807 & NdH$_{2}$ & $Fm\bar{3}m$ & 5.17 & 1.64 & nims.7639 \\
78 & 4296388029 & ScB$_{2}$ & $P6/mmm$ & 5.15 & 1.71 & nims.6966 \\
79 & 4295498994 & Sm$_{2}$Se$_{4}$ & $P4/nmm$ & 5.12 & 1.53 & nims.8489 \\
80 & 4295418071 & TmB$_{2}$ & $P6/mmm$ & 5.10 & 1.71 & nims.6973 \\
81 & 4295420547 & PrH$_{2}$ & $Fm\bar{3}m$ & 5.09 & 1.66 & nims.7640 \\
82 & 4295417937 & LiIr & $P\bar{6}m2$ & 5.08 & 1.76 & nims.7794 \\
83 & 4296371475 & La$_{2}$S$_{4}$ & $P4/nmm$ & 5.07 & 1.61 & nims.7871 \\
84 & 4295498873 & DyB$_{6}$ & $Pm\bar{3}m$ & 5.06 & 1.30 & nims.7009 \\
85 & 4295498942 & TbB$_{6}$ & $Pm\bar{3}m$ & 5.06 & 1.32 & nims.7021 \\
86 & 4296929906 & GdB$_{6}$ & $Pm\bar{3}m$ & 5.06 & 1.28 & nims.7012 \\
87 & 4295500683 & HoB$_{6}$ & $Pm\bar{3}m$ & 5.05 & 1.29 & nims.7013 \\
88 & 4295229053 & AlPt & $Pm\bar{3}m$ & 5.05 & 1.50 & nims.6645 \\
89 & 4295500575 & ErB$_{6}$ & $Pm\bar{3}m$ & 5.04 & 1.34 & nims.7010 \\
90 & 4296597526 & EuB$_{6}$ & $Pm\bar{3}m$ & 5.04 & 1.29 & nims.7011 \\
91 & 4295515950 & SmSe & $Fm\bar{3}m$ & 5.02 & 1.29 & nims.8483 \\
92 & 4295422786 & TmB$_{6}$ & $Pm\bar{3}m$ & 5.02 & 1.33 & nims.7022 \\
93 & 4296914405 & SmB$_{6}$ & $Pm\bar{3}m$ & 5.02 & 1.27 & nims.7020 \\
94 & 4295492510 & YB$_{6}$ & $Pm\bar{3}m$ & 5.00 & 1.33 & nims.7023 \\
95 & 4295498589 & NdB$_{6}$ & $Pm\bar{3}m$ & 4.99 & 1.25 & nims.7018 \\
96 & 4296787565 & PrB$_{6}$ & $Pm\bar{3}m$ & 4.98 & 1.28 & nims.7019 \\
97 & 4295523167 & YbB$_{6}$ & $Pm\bar{3}m$ & 4.96 & 1.32 & nims.7024 \\
98 & 4296693709 & ErB$_{2}$ & $P6/mmm$ & 4.96 & 1.76 & nims.6954 \\
99 & 4295498997 & Pr$_{2}$Se$_{4}$ & $P4/nmm$ & 4.95 & 1.64 & nims.8287 \\
100 & 4295424347 & CeB$_{6}$ & $Pm\bar{3}m$ & 4.94 & 1.24 & nims.7008 \\
101 & 4295419612 & InNi & $Pm\bar{3}m$ & 4.93 & 1.81 & nims.7745 \\
102 & 4295267338 & LuB$_{6}$ & $Pm\bar{3}m$ & 4.91 & 1.37 & nims.7016 \\
103 & 4296897407 & ScH$_{2}$ & $Fm\bar{3}m$ & 4.83 & 1.81 & nims.7641 \\
104 & 4296693708 & HoB$_{2}$ & $P6/mmm$ & 4.83 & 1.82 & nims.6956 \\
105 & 4295417406 & LuPd & $Pm\bar{3}m$ & 4.79 & 1.86 & nims.7913 \\
106 & 4295424954 & YSe & $Fm\bar{3}m$ & 4.76 & 1.29 & nims.8488 \\
107 & 4295501701 & TbSe & $R\bar{3}m$ & 4.76 & 1.23 & nims.8485 \\
108 & 4296934705 & SnAs & $Fm\bar{3}m$ & 4.75 & 1.94 & nims.6775 \\
109 & 4295345617 & PrTe & $Fm\bar{3}m$ & 4.74 & 1.51 & nims.8292 \\
110 & 4295281740 & ZnAu & $Pm\bar{3}m$ & 4.74 & 1.40 & nims.6861 \\
111 & 4295496255 & MgIn & $P4/mmm$ & 4.71 & 0.26 & nims.7739 \\
112 & 4296899494 & DyB$_{2}$ & $P6/mmm$ & 4.71 & 1.86 & nims.6953 \\
113 & 4296597519 & YbPd & $Pm\bar{3}m$ & 4.71 & 1.87 & nims.8237 \\
114 & 4296601461 & SrN$_{2}$ & $I4/mmm$ & 4.71 & 0.67 & nims.8005 \\
115 & 4296219277 & Be$_{5}$Au & $F\bar{4}3m$ & 4.70 & 1.85 & nims.6809 \\
116 & 4295492882 & YB$_{2}$ & $P6/mmm$ & 4.70 & 1.86 & nims.6977 \\
117 & 4295499041 & NdTe & $Fm\bar{3}m$ & 4.70 & 1.54 & nims.8074 \\
118 & 4296874762 & InPd & $Pm\bar{3}m$ & 4.68 & 1.43 & nims.7749 \\
119 & 4296598648 & LiAg & $Pm\bar{3}m$ & 4.67 & 0.53 & nims.6547 \\
120 & 4295420550 & LaH$_{2}$ & $Fm\bar{3}m$ & 4.67 & 1.82 & nims.7636 \\
121 & 4295349036 & DySe & $Fm\bar{3}m$ & 4.66 & 1.20 & nims.7380 \\
122 & 4295496254 & MgIn$_{3}$ & $Pm\bar{3}m$ & 4.64 & 0.26 & nims.7773 \\
123 & 4295425327 & LaB$_{6}$ & $Pm\bar{3}m$ & 4.62 & 1.39 & nims.7015 \\
124 & 4296199654 & SmTe & $Fm\bar{3}m$ & 4.59 & 1.56 & nims.8538 \\
125 & 4295349037 & HoSe & $Fm\bar{3}m$ & 4.56 & 1.19 & nims.7712 \\
126 & 4295495404 & TmPd & $Pm\bar{3}m$ & 4.55 & 1.90 & nims.8233 \\
127 & 4295974819 & TbB$_{2}$ & $P6/mmm$ & 4.54 & 1.92 & nims.6970 \\
128 & 4295494407 & ScPt & $Pm\bar{3}m$ & 4.52 & 1.81 & nims.8308 \\
129 & 4295228641 & MgPd & $Pm\bar{3}m$ & 4.47 & 1.01 & nims.7944 \\
130 & 4295418072 & SmB$_{2}$ & $P6/mmm$ & 4.47 & 2.01 & nims.6967 \\
131 & 4295219220 & TbTe & $Fm\bar{3}m$ & 4.46 & 1.56 & nims.8579 \\
132 & 4296601460 & CaN$_{2}$ & $I4/mmm$ & 4.45 & 0.62 & nims.7206 \\
133 & 4296367640 & TiN & $Fm\bar{3}m$ & 4.45 & 0.88 & nims.8002 \\
134 & 4295349038 & ErSe & $Fm\bar{3}m$ & 4.45 & 1.18 & nims.7428 \\
135 & 4296268338 & GeAs & $I4mm$ & 4.42 & 2.10 & nims.6757 \\
136 & 4295424953 & YTe & $Fm\bar{3}m$ & 4.42 & 1.60 & nims.8595 \\
137 & 4295219136 & ErPd & $Pm\bar{3}m$ & 4.41 & 1.91 & nims.7415 \\
138 & 4295219236 & DyTe & $Fm\bar{3}m$ & 4.39 & 1.55 & nims.7389 \\
139 & 4296933069 & HPd & $Fm\bar{3}m$ & 4.38 & 2.16 & nims.7629 \\
140 & 4295499482 & Al$_{2}$Au & $Fm\bar{3}m$ & 4.36 & 1.12 & nims.6667 \\
141 & 4295424948 & ScSe & $Fm\bar{3}m$ & 4.34 & 1.70 & nims.8476 \\
142 & 4295422656 & Mg$_{12}$In$_{4}$ & $R\bar{3}m$ & 4.33 & 0.22 & nims.7741 \\
143 & 4295349039 & TmSe & $Fm\bar{3}m$ & 4.32 & 1.18 & nims.8487 \\
144 & 4295492644 & HoTe & $Fm\bar{3}m$ & 4.29 & 1.60 & nims.7720 \\
145 & 4295494230 & K$_{4}$Na$_{8}$ & $P6_{3}/mmc$ & 4.28 & 0.63 & nims.7850 \\
146 & 4295219135 & HoPd & $Pm\bar{3}m$ & 4.23 & 1.92 & nims.7701 \\
147 & 4295494695 & ErTe & $Fm\bar{3}m$ & 4.18 & 1.68 & nims.7437 \\
148 & 4295217453 & Tc$_{2}$B$_{4}$ & $P6_{3}/mmc$ & 4.16 & 2.00 & nims.6971 \\
149 & 4295417757 & Al$_{2}$Pd & $Fm\bar{3}m$ & 4.16 & 0.86 & nims.6678 \\
150 & 4295425547 & MgAu & $Pm\bar{3}m$ & 4.06 & 0.45 & nims.6831 \\
151 & 4296120215 & TmTe & $Fm\bar{3}m$ & 4.05 & 1.76 & nims.8594 \\
152 & 4296178154 & Li$_{2}$Zn$_{2}$ & $Fd\bar{3}m$ & 4.04 & 0.76 & nims.7898 \\
153 & 4295424951 & LuSe & $Fm\bar{3}m$ & 4.04 & 1.15 & nims.7925 \\
154 & 4296078107 & Ba$_{2}$N$_{4}$ & $C2/c$ & 4.03 & 0.94 & nims.7035 \\
155 & 4295495405 & DyPd & $Pm\bar{3}m$ & 4.02 & 1.95 & nims.7367 \\
156 & 4296674750 & TmI$_{2}$ & $P\bar{3}m1$ & 4.02 & 2.05 & nims.7735 \\
157 & 4295227554 & MgAg & $Pm\bar{3}m$ & 3.96 & 1.64 & nims.6548 \\
158 & 4295493940 & ScPd & $Pm\bar{3}m$ & 3.94 & 2.27 & nims.8220 \\
159 & 4295420728 & LaS & $Fm\bar{3}m$ & 3.92 & 1.56 & nims.7870 \\
160 & 4295425445 & LuRu & $Pm\bar{3}m$ & 3.86 & 1.45 & nims.7920 \\
161 & 4296804432 & LiRh & $P\bar{6}m2$ & 3.80 & 2.27 & nims.7893 \\
162 & 4295219312 & LuTe & $Fm\bar{3}m$ & 3.79 & 1.96 & nims.7931 \\
163 & 4296595239 & ZnPt & $P4/mmm$ & 3.77 & 2.20 & nims.8323 \\
164 & 4296219643 & Mg$_{6}$In$_{3}$ & $P\bar{6}2m$ & 3.75 & 0.25 & nims.7740 \\
165 & 4295496828 & TmB$_{12}$ & $Fm\bar{3}m$ & 3.70 & 2.00 & nims.6922 \\
166 & 4296785408 & ErB$_{12}$ & $Fm\bar{3}m$ & 3.70 & 2.01 & nims.6917 \\
167 & 4296401092 & HoB$_{12}$ & $Fm\bar{3}m$ & 3.70 & 2.04 & nims.6919 \\
168 & 4296167303 & Ca$_{2}$N & $R\bar{3}m$ & 3.70 & 2.25 & nims.7224 \\
169 & 4295418220 & AlAu$_{2}$ & $I4/mmm$ & 3.69 & 2.41 & nims.6613 \\
170 & 4296489224 & DyB$_{12}$ & $Fm\bar{3}m$ & 3.69 & 2.00 & nims.6916 \\
171 & 4295418185 & Li$_{2}$Pt & $P6/mmm$ & 3.69 & 2.38 & nims.7900 \\
172 & 4295420753 & TbB$_{12}$ & $Fm\bar{3}m$ & 3.68 & 1.97 & nims.6921 \\
173 & 4295420504 & Lu$_{2}$Te$_{4}$ & $P4/nmm$ & 3.67 & 1.81 & nims.7932 \\
174 & 4295424151 & ZrB$_{12}$ & $Fm\bar{3}m$ & 3.67 & 1.95 & nims.6924 \\
175 & 4295227463 & HfB$_{12}$ & $Fm\bar{3}m$ & 3.66 & 1.86 & nims.6918 \\
176 & 4295424839 & YB$_{12}$ & $Fm\bar{3}m$ & 3.65 & 2.02 & nims.6923 \\
177 & 4296218655 & Li$_{3}$Al$_{2}$ & $R\bar{3}m$ & 3.64 & 2.02 & nims.6674 \\
178 & 4295500417 & Yb$_{2}$Te$_{4}$ & $P4/nmm$ & 3.63 & 1.81 & nims.8602 \\
179 & 4295418060 & Li$_{2}$Pd & $P6/mmm$ & 3.63 & 2.42 & nims.7899 \\
180 & 4295494411 & ScRu & $Pm\bar{3}m$ & 3.62 & 1.34 & nims.8417 \\
181 & 4295498953 & LaSe & $Fm\bar{3}m$ & 3.60 & 1.75 & nims.7873 \\
182 & 4295420502 & Tm$_{2}$Te$_{4}$ & $P4/nmm$ & 3.58 & 1.90 & nims.8600 \\
183 & 4295499214 & Cu$_{3}$Sn & $Fm\bar{3}m$ & 3.58 & 1.49 & nims.7337 \\
184 & 4295422687 & LiAl$_{3}$ & $Pm\bar{3}m$ & 3.58 & 0.22 & nims.6701 \\
185 & 4296189090 & TaC & $Fm\bar{3}m$ & 3.57 & 1.54 & nims.7151 \\
186 & 4295420505 & Er$_{2}$Te$_{4}$ & $P4/nmm$ & 3.54 & 2.07 & nims.7438 \\
187 & 4295218825 & Na$_{4}$Au$_{2}$ & $I4/mcm$ & 3.53 & 2.51 & nims.6833 \\
188 & 4296889895 & Mg$_{4}$Zn$_{8}$ & $P6_{3}/mmc$ & 3.50 & 0.22 & nims.7952 \\
189 & 4295420503 & Ho$_{2}$Te$_{4}$ & $P4/nmm$ & 3.50 & 2.11 & nims.7721 \\
190 & 4295424629 & SnSb & $Fm\bar{3}m$ & 3.50 & 0.40 & nims.8455 \\
191 & 4295425709 & BeRh & $Pm\bar{3}m$ & 3.50 & 2.27 & nims.7079 \\
192 & 4296915361 & ScB$_{12}$ & $I4/mmm$ & 3.49 & 2.16 & nims.6920 \\
193 & 4295974964 & Mg$_{2}$Cu$_{4}$ & $Fd\bar{3}m$ & 3.48 & 1.02 & nims.7320 \\
194 & 4295345058 & Dy$_{2}$Te$_{4}$ & $P4/nmm$ & 3.47 & 2.15 & nims.7390 \\
195 & 4295494553 & ScNi & $Pm\bar{3}m$ & 3.47 & 2.58 & nims.8100 \\
196 & 4295420501 & Y$_{2}$Te$_{4}$ & $P4/nmm$ & 3.45 & 2.07 & nims.8601 \\
197 & 4295997581 & PrPd$_{3}$ & $Pm\bar{3}m$ & 3.44 & 2.44 & nims.8250 \\
198 & 4295498496 & Tb$_{2}$Te$_{4}$ & $P4/nmm$ & 3.44 & 2.18 & nims.8580 \\
199 & 4295500760 & CePd$_{3}$ & $Pm\bar{3}m$ & 3.42 & 2.46 & nims.7236 \\
200 & 4295227745 & NdPd$_{3}$ & $Pm\bar{3}m$ & 3.42 & 2.46 & nims.8054 \\
\end{longtable}
}

\clearpage
\subsection*{S3. The top 200 candidates with the highest \FOMSPP}
The database containing 2,094 materials is stored in the NIMS Materials Data Repository (MDR): \url{https://doi.org/10.48505/nims.8629}. The DOI for each material can be accessed via its full URL, as shown in the example: \url{https://doi.org/10.48505/nims.7073}

\medskip
{\small
\setlength{\tabcolsep}{6pt}
\renewcommand{\arraystretch}{0.95}
\begin{longtable}{| c | c | l | l | c | c | c |}
\hline
No. & \shortstack[c]{AtomWork-Adv\\Material ID} & Material & Space group & Max.\ $\mathrm{FOM}_{\mathrm{SPP}}$ & \shortstack[c]{Wavelength\\at Max. (\um)} & \shortstack[c]{DOI\\(NIMS MDR)} \\ \hline
\endfirsthead
\hline
No. & \shortstack[c]{AtomWork-Adv\\Material ID} & Material & Space group & Max.\ $\mathrm{FOM}_{\mathrm{SPP}}$ & \shortstack[c]{Wavelength\\at Max. (\um)} & \shortstack[c]{DOI\\(NIMS MDR)} \\ \hline
\endhead
\hline
\endfoot
\hline
\endlastfoot
1 & 4296572924 & TeAs & $Fm\bar{3}m$ & 5953.59 & 12.92 & nims.6778 \\
2 & 4295425201 & BeCu & $Pm\bar{3}m$ & 4665.52 & 12.40 & nims.7073 \\
3 & 4295281740 & ZnAu & $Pm\bar{3}m$ & 4509.38 & 12.40 & nims.6861 \\
4 & 4296928516 & ZnCu & $Pm\bar{3}m$ & 4337.31 & 12.91 & nims.7314 \\
5 & 4295496255 & MgIn & $P4/mmm$ & 4327.80 & 12.91 & nims.7739 \\
6 & 4295495984 & ZnAg & $Pm\bar{3}m$ & 4268.87 & 12.91 & nims.6563 \\
7 & 4295421158 & Be$_{2}$B & $Fm\bar{3}m$ & 4036.65 & 12.91 & nims.6926 \\
8 & 4296107469 & AlB$_{2}$ & $P6/mmm$ & 4034.98 & 12.40 & nims.6616 \\
9 & 4295420498 & SnP & $Fm\bar{3}m$ & 4012.94 & 12.40 & nims.8190 \\
10 & 4296934705 & SnAs & $Fm\bar{3}m$ & 3948.61 & 12.40 & nims.6775 \\
11 & 4295514199 & AlCu$_{3}$ & $Fm\bar{3}m$ & 3891.62 & 12.40 & nims.6618 \\
12 & 4295425547 & MgAu & $Pm\bar{3}m$ & 3875.63 & 12.40 & nims.6831 \\
13 & 4295502119 & BiTe & $Fm\bar{3}m$ & 3758.81 & 13.48 & nims.7125 \\
14 & 4295422687 & LiAl$_{3}$ & $Pm\bar{3}m$ & 3685.35 & 12.91 & nims.6701 \\
15 & 4295424629 & SnSb & $Fm\bar{3}m$ & 3675.98 & 12.91 & nims.8455 \\
16 & 4296200679 & CuAu & $P4/mmm$ & 3674.15 & 12.40 & nims.6811 \\
17 & 4296183120 & HfN & $Fm\bar{3}m$ & 3641.87 & 12.91 & nims.7654 \\
18 & 4296219625 & Sb$_{3}$Au & $Im\bar{3}m$ & 3639.13 & 14.09 & nims.6841 \\
19 & 4295495057 & TaB$_{2}$ & $P6/mmm$ & 3565.06 & 13.48 & nims.6968 \\
20 & 4295425560 & LiTl & $Pm\bar{3}m$ & 3554.45 & 12.91 & nims.7897 \\
21 & 4295425709 & BeRh & $Pm\bar{3}m$ & 3502.83 & 12.91 & nims.7079 \\
22 & 4295419989 & AlOs & $Pm\bar{3}m$ & 3488.20 & 12.91 & nims.6637 \\
23 & 4295227554 & MgAg & $Pm\bar{3}m$ & 3481.35 & 12.40 & nims.6548 \\
24 & 4295419672 & TlSn & $P4/mmm$ & 3443.34 & 12.91 & nims.8552 \\
25 & 4295421636 & Al$_{4}$Cu$_{2}$ & $I4/mcm$ & 3434.12 & 13.48 & nims.6670 \\
26 & 4295424870 & AlAu & $Pm\bar{3}m$ & 3385.28 & 14.09 & nims.6611 \\
27 & 4295496254 & MgIn$_{3}$ & $Pm\bar{3}m$ & 3320.97 & 13.48 & nims.7773 \\
28 & 4295417937 & LiIr & $P\bar{6}m2$ & 3293.54 & 12.40 & nims.7794 \\
29 & 4296682381 & ZrN & $Fm\bar{3}m$ & 3289.43 & 12.91 & nims.8004 \\
30 & 4295417757 & Al$_{2}$Pd & $Fm\bar{3}m$ & 3246.20 & 12.91 & nims.6678 \\
31 & 4296933201 & LiBi & $P4/mmm$ & 3200.53 & 12.91 & nims.7107 \\
32 & 4296218763 & GeP & $I4mm$ & 3186.85 & 12.40 & nims.7574 \\
33 & 4295419675 & Mg$_{4}$Al$_{8}$ & $I4_{1}/amd$ & 3162.12 & 14.76 & nims.6676 \\
34 & 4296189090 & TaC & $Fm\bar{3}m$ & 3144.31 & 12.91 & nims.7151 \\
35 & 4295502120 & BiSe & $Fm\bar{3}m$ & 3095.94 & 12.92 & nims.7121 \\
36 & 4296914380 & B$_{2}$Mo & $P6/mmm$ & 3082.89 & 12.92 & nims.6959 \\
37 & 4295425562 & MgTl & $Pm\bar{3}m$ & 3079.26 & 12.92 & nims.7951 \\
38 & 4295493830 & Al$_{2}$Pt & $Fm\bar{3}m$ & 3055.45 & 12.91 & nims.6679 \\
39 & 4296804432 & LiRh & $P\bar{6}m2$ & 3043.52 & 12.40 & nims.7893 \\
40 & 4296682955 & TlSb & $Pm\bar{3}m$ & 3042.72 & 13.48 & nims.8460 \\
41 & 4295498167 & SmO & $Fm\bar{3}m$ & 3017.76 & 12.40 & nims.8147 \\
42 & 4295425540 & Ga$_{2}$Pt & $Fm\bar{3}m$ & 3015.88 & 12.91 & nims.7501 \\
43 & 4296268338 & GeAs & $I4mm$ & 3015.75 & 12.40 & nims.6757 \\
44 & 4296178154 & Li$_{2}$Zn$_{2}$ & $Fd\bar{3}m$ & 3008.05 & 12.91 & nims.7898 \\
45 & 4295419664 & Ga$_{2}$Cu & $P4/mmm$ & 3004.29 & 12.91 & nims.7290 \\
46 & 4296897443 & NbB$_{2}$ & $P6/mmm$ & 2982.23 & 13.48 & nims.6961 \\
47 & 4295502469 & MgAg$_{3}$ & $Pm\bar{3}m$ & 2957.54 & 13.48 & nims.6592 \\
48 & 4296682956 & TlBi & $Pm\bar{3}m$ & 2925.51 & 13.48 & nims.7126 \\
49 & 4295229053 & AlPt & $Pm\bar{3}m$ & 2873.48 & 12.91 & nims.6645 \\
50 & 4295499326 & AlPd & $Pm\bar{3}m$ & 2869.94 & 12.91 & nims.6639 \\
51 & 4296217867 & In$_{2}$Sb$_{2}$ & $Pmmn$ & 2858.14 & 12.91 & nims.7757 \\
52 & 4295227784 & In$_{2}$Au$_{6}$ & $Pmmn$ & 2843.19 & 13.48 & nims.6890 \\
53 & 4296268650 & PrO & $Fm\bar{3}m$ & 2808.58 & 12.40 & nims.8145 \\
54 & 4295217369 & TiTc & $Pm\bar{3}m$ & 2794.86 & 12.91 & nims.8588 \\
55 & 4295497450 & InAg$_{3}$ & $Pm\bar{3}m$ & 2789.30 & 13.48 & nims.6591 \\
56 & 4296678413 & Mo$_{2}$N$_{2}$ & $P6_{3}/mmc$ & 2785.81 & 13.48 & nims.7975 \\
57 & 4296598648 & LiAg & $Pm\bar{3}m$ & 2781.59 & 12.91 & nims.6547 \\
58 & 4295521940 & In$_{2}$Pt & $Fm\bar{3}m$ & 2778.89 & 12.91 & nims.7765 \\
59 & 4295496342 & PIr$_{2}$ & $Fm\bar{3}m$ & 2758.50 & 12.91 & nims.7818 \\
60 & 4296367640 & TiN & $Fm\bar{3}m$ & 2758.16 & 12.91 & nims.8002 \\
61 & 4295499222 & AlRu & $Pm\bar{3}m$ & 2731.20 & 12.91 & nims.6654 \\
62 & 4295418220 & AlAu$_{2}$ & $I4/mmm$ & 2724.84 & 12.91 & nims.6613 \\
63 & 4295423714 & CeO & $Fm\bar{3}m$ & 2718.03 & 12.40 & nims.7235 \\
64 & 4296022945 & NbC & $Fm\bar{3}m$ & 2650.83 & 12.91 & nims.7148 \\
65 & 4295499214 & Cu$_{3}$Sn & $Fm\bar{3}m$ & 2636.77 & 12.91 & nims.7337 \\
66 & 4296874762 & InPd & $Pm\bar{3}m$ & 2632.97 & 12.91 & nims.7749 \\
67 & 4296907434 & Ga$_{2}$Au & $Fm\bar{3}m$ & 2619.09 & 12.91 & nims.6820 \\
68 & 4295502146 & LuSi$_{2}$ & $P6/mmm$ & 2603.52 & 13.48 & nims.7928 \\
69 & 4296595239 & ZnPt & $P4/mmm$ & 2599.27 & 12.91 & nims.8323 \\
70 & 4295499482 & Al$_{2}$Au & $Fm\bar{3}m$ & 2563.39 & 13.48 & nims.6667 \\
71 & 4295217374 & HfTc & $Pm\bar{3}m$ & 2543.56 & 12.91 & nims.7675 \\
72 & 4295497540 & LuC$_{2}$ & $I4/mmm$ & 2540.10 & 12.91 & nims.7167 \\
73 & 4295422635 & BePd & $Pm\bar{3}m$ & 2526.26 & 12.91 & nims.7076 \\
74 & 4295502147 & YbSi$_{2}$ & $P6/mmm$ & 2521.73 & 13.48 & nims.8519 \\
75 & 4295493210 & TmC$_{2}$ & $I4/mmm$ & 2491.46 & 12.91 & nims.7172 \\
76 & 4296687013 & B$_{2}$W$_{2}$ & $Cmcm$ & 2455.66 & 13.48 & nims.6950 \\
77 & 4295427900 & NbRu$_{3}$ & $Pm\bar{3}m$ & 2454.54 & 14.09 & nims.8026 \\
78 & 4295218731 & ErC$_{2}$ & $I4/mmm$ & 2454.36 & 12.91 & nims.7164 \\
79 & 4296694176 & CoN & $F\bar{4}3m$ & 2454.27 & 13.48 & nims.7247 \\
80 & 4295980453 & Sn$_{2}$Au$_{2}$ & $P6_{3}/mmc$ & 2452.67 & 12.91 & nims.6846 \\
81 & 4296219005 & CuPt & $R\bar{3}m$ & 2451.51 & 13.48 & nims.7296 \\
82 & 4296790649 & YbSn$_{3}$ & $Pm\bar{3}m$ & 2451.16 & 14.09 & nims.8564 \\
83 & 4296785290 & LuS & $Fm\bar{3}m$ & 2435.40 & 12.91 & nims.7922 \\
84 & 4296268372 & LiPt & $P\bar{6}m2$ & 2417.00 & 12.91 & nims.7890 \\
85 & 4295494407 & ScPt & $Pm\bar{3}m$ & 2414.83 & 12.91 & nims.8308 \\
86 & 4295509453 & HoC$_{2}$ & $I4/mmm$ & 2409.72 & 12.91 & nims.7165 \\
87 & 4295494411 & ScRu & $Pm\bar{3}m$ & 2406.87 & 12.91 & nims.8417 \\
88 & 4295492855 & TmSi$_{2}$ & $P6/mmm$ & 2393.57 & 13.48 & nims.8516 \\
89 & 4295345339 & DyC$_{2}$ & $I4/mmm$ & 2360.82 & 12.91 & nims.7163 \\
90 & 4295425445 & LuRu & $Pm\bar{3}m$ & 2356.99 & 12.91 & nims.7920 \\
91 & 4295420483 & ErSn$_{3}$ & $Pm\bar{3}m$ & 2347.47 & 14.09 & nims.7435 \\
92 & 4296933206 & NaBi & $P4/mmm$ & 2338.49 & 13.48 & nims.7109 \\
93 & 4296217334 & AlNi & $Pm\bar{3}m$ & 2335.57 & 13.48 & nims.6636 \\
94 & 4296795491 & LuGa$_{3}$ & $Pm\bar{3}m$ & 2333.46 & 13.48 & nims.7520 \\
95 & 4295497163 & Sn$_{2}$Pt$_{2}$ & $P6_{3}/mmc$ & 2332.81 & 12.91 & nims.8312 \\
96 & 4296195582 & TmS & $Fm\bar{3}m$ & 2331.88 & 12.91 & nims.8439 \\
97 & 4295497517 & TbC$_{2}$ & $I4/mmm$ & 2321.88 & 12.91 & nims.7171 \\
98 & 4295218871 & In$_{4}$Ag$_{2}$ & $I4/mcm$ & 2321.33 & 14.09 & nims.6544 \\
99 & 4295229026 & In$_{2}$Au & $Fm\bar{3}m$ & 2320.29 & 12.91 & nims.6826 \\
100 & 4296777822 & ZnRh & $Pm\bar{3}m$ & 2312.14 & 12.91 & nims.8392 \\
101 & 4295420486 & HoSn$_{3}$ & $Pm\bar{3}m$ & 2309.67 & 14.09 & nims.7718 \\
102 & 4295501962 & Ag$_{3}$Pt & $Pm\bar{3}m$ & 2289.66 & 12.91 & nims.6593 \\
103 & 4295493688 & YC$_{2}$ & $I4/mmm$ & 2284.87 & 12.91 & nims.7173 \\
104 & 4296687155 & MgB$_{2}$ & $P6/mmm$ & 2283.71 & 12.91 & nims.6957 \\
105 & 4295493678 & ErS & $Fm\bar{3}m$ & 2280.71 & 12.91 & nims.7425 \\
106 & 4295493933 & ZrIr & $Pm\bar{3}m$ & 2280.35 & 13.48 & nims.7813 \\
107 & 4296319075 & GaNi & $Pm\bar{3}m$ & 2279.80 & 13.48 & nims.7476 \\
108 & 4295228052 & ErSi$_{2}$ & $P6/mmm$ & 2278.02 & 13.48 & nims.7432 \\
109 & 4295420485 & DySn$_{3}$ & $Pm\bar{3}m$ & 2276.06 & 14.09 & nims.7387 \\
110 & 4295417406 & LuPd & $Pm\bar{3}m$ & 2269.77 & 12.91 & nims.7913 \\
111 & 4296675943 & BePd$_{2}$ & $I4/mmm$ & 2268.86 & 12.91 & nims.7077 \\
112 & 4296899770 & YSn$_{3}$ & $Pm\bar{3}m$ & 2262.72 & 14.09 & nims.8562 \\
113 & 4296268909 & Bi$_{2}$Pt$_{2}$ & $P6_{3}/mmc$ & 2258.54 & 13.48 & nims.7117 \\
114 & 4295279511 & TbSn$_{3}$ & $Pm\bar{3}m$ & 2248.06 & 14.09 & nims.8558 \\
115 & 4296685528 & ZnPd & $P4/mmm$ & 2243.75 & 12.91 & nims.8238 \\
116 & 4296916323 & SiPt$_{2}$ & $I4/mmm$ & 2239.49 & 12.92 & nims.8327 \\
117 & 4295500715 & HoS & $Fm\bar{3}m$ & 2234.69 & 12.91 & nims.7710 \\
118 & 4295417981 & HoSi$_{2}$ & $P6/mmm$ & 2218.29 & 13.48 & nims.7715 \\
119 & 4296874882 & NdSn$_{3}$ & $Pm\bar{3}m$ & 2212.78 & 14.09 & nims.8073 \\
120 & 4295217663 & SmSn$_{3}$ & $Pm\bar{3}m$ & 2206.86 & 14.09 & nims.8537 \\
121 & 4295219344 & PrSn$_{3}$ & $Pm\bar{3}m$ & 2204.06 & 14.09 & nims.8291 \\
122 & 4296915579 & DyS & $Fm\bar{3}m$ & 2191.20 & 12.91 & nims.7377 \\
123 & 4295492852 & DySi$_{2}$ & $P6/mmm$ & 2188.61 & 13.48 & nims.7385 \\
124 & 4295419172 & MgRh & $P4/mmm$ & 2184.72 & 12.91 & nims.7949 \\
125 & 4295424759 & W$_{2}$C & $P\bar{3}m1$ & 2181.83 & 13.48 & nims.7157 \\
126 & 4295501322 & Cu$_{3}$Pd & $P4/mmm$ & 2169.19 & 12.91 & nims.7333 \\
127 & 4295998587 & TmGa$_{3}$ & $Pm\bar{3}m$ & 2165.99 & 13.48 & nims.7537 \\
128 & 4295502144 & TbSi$_{2}$ & $P6/mmm$ & 2160.09 & 13.48 & nims.8515 \\
129 & 4295498504 & TbS & $Fm\bar{3}m$ & 2150.26 & 12.91 & nims.8435 \\
130 & 4295227463 & HfB$_{12}$ & $Fm\bar{3}m$ & 2143.16 & 12.91 & nims.6918 \\
131 & 4295498609 & ScGa$_{3}$ & $Pm\bar{3}m$ & 2138.08 & 13.48 & nims.7530 \\
132 & 4296597519 & YbPd & $Pm\bar{3}m$ & 2137.70 & 12.91 & nims.8237 \\
133 & 4295424951 & LuSe & $Fm\bar{3}m$ & 2126.22 & 12.91 & nims.7925 \\
134 & 4295492689 & SmC$_{2}$ & $I4/mmm$ & 2126.09 & 12.91 & nims.7170 \\
135 & 4296917754 & Li$_{3}$Sn$_{3}$ & $P2/m$ & 2123.21 & 14.09 & nims.7896 \\
136 & 4296182425 & Te$_{2}$Au & $C2/m$ & 2113.50 & 14.09 & nims.6850 \\
137 & 4295424654 & LaSn$_{3}$ & $Pm\bar{3}m$ & 2093.20 & 14.09 & nims.7877 \\
138 & 4295229361 & HfRh & $Pm\bar{3}m$ & 2090.98 & 13.48 & nims.7666 \\
139 & 4295419612 & InNi & $Pm\bar{3}m$ & 2087.31 & 13.48 & nims.7745 \\
140 & 4295228064 & YS & $Fm\bar{3}m$ & 2072.58 & 12.91 & nims.8443 \\
141 & 4295349039 & TmSe & $Fm\bar{3}m$ & 2068.75 & 12.91 & nims.8487 \\
142 & 4296598647 & Li$_{2}$Ag$_{2}$ & $I4_{1}/amd$ & 2062.79 & 13.48 & nims.6546 \\
143 & 4295424151 & ZrB$_{12}$ & $Fm\bar{3}m$ & 2061.22 & 12.91 & nims.6924 \\
144 & 4295267429 & CaTl$_{3}$ & $Pm\bar{3}m$ & 2054.10 & 14.76 & nims.7218 \\
145 & 4296933069 & HPd & $Fm\bar{3}m$ & 2047.10 & 12.40 & nims.7629 \\
146 & 4295217856 & Mo$_{2}$Rh$_{2}$ & $Pmma$ & 2044.21 & 14.09 & nims.7983 \\
147 & 4295417487 & HoGa$_{3}$ & $Pm\bar{3}m$ & 2034.00 & 13.48 & nims.7516 \\
148 & 4295280699 & B$_{2}$Mo$_{2}$ & $Cmcm$ & 2033.36 & 13.48 & nims.6931 \\
149 & 4295493867 & SmS & $Fm\bar{3}m$ & 2033.04 & 12.91 & nims.8434 \\
150 & 4295228641 & MgPd & $Pm\bar{3}m$ & 2031.25 & 14.09 & nims.7944 \\
151 & 4295349038 & ErSe & $Fm\bar{3}m$ & 2030.71 & 12.91 & nims.7428 \\
152 & 4295425579 & NdC$_{2}$ & $I4/mmm$ & 2022.66 & 12.91 & nims.7168 \\
153 & 4296611183 & Sb$_{2}$Pd$_{2}$ & $P6_{3}/mmc$ & 2016.62 & 13.48 & nims.8218 \\
154 & 4295495140 & PRh$_{2}$ & $Fm\bar{3}m$ & 2013.47 & 12.91 & nims.8185 \\
155 & 4296268807 & ZrRh & $Pm\bar{3}m$ & 2009.71 & 13.48 & nims.8393 \\
156 & 4295495404 & TmPd & $Pm\bar{3}m$ & 2007.38 & 12.91 & nims.8233 \\
157 & 4295495615 & Mo$_{2}$Ir$_{2}$ & $Pmma$ & 2004.05 & 13.48 & nims.7797 \\
158 & 4295417489 & DyGa$_{3}$ & $Pm\bar{3}m$ & 2001.60 & 13.48 & nims.7354 \\
159 & 4295494895 & Li$_{3}$Tl & $Fm\bar{3}m$ & 2000.25 & 12.91 & nims.7905 \\
160 & 4296216488 & Bi$_{2}$Pd$_{2}$ & $P6_{3}/mmc$ & 1994.92 & 13.48 & nims.7114 \\
161 & 4295349037 & HoSe & $Fm\bar{3}m$ & 1991.72 & 12.91 & nims.7712 \\
162 & 4295509676 & Li$_{4}$Sn$_{10}$ & $P4/mbm$ & 1990.53 & 15.50 & nims.7902 \\
163 & 4296902000 & TbGa$_{3}$ & $Pm\bar{3}m$ & 1988.30 & 13.48 & nims.7534 \\
164 & 4296471067 & CrN & $Fm\bar{3}m$ & 1988.01 & 14.09 & nims.7270 \\
165 & 4295974798 & Sb$_{2}$Ir$_{2}$ & $P6_{3}/mmc$ & 1987.29 & 12.92 & nims.7800 \\
166 & 4295493940 & ScPd & $Pm\bar{3}m$ & 1976.89 & 12.91 & nims.8220 \\
167 & 4295423875 & PrC$_{2}$ & $I4/mmm$ & 1966.96 & 12.91 & nims.7169 \\
168 & 4295492977 & NdS & $Fm\bar{3}m$ & 1959.17 & 12.91 & nims.8065 \\
169 & 4296784073 & Cu$_{4}$Sb$_{2}$ & $P4/nmm$ & 1958.21 & 13.48 & nims.7323 \\
170 & 4295349036 & DySe & $Fm\bar{3}m$ & 1955.66 & 12.91 & nims.7380 \\
171 & 4296268315 & ZrPd & $Pm\bar{3}m$ & 1940.69 & 13.48 & nims.8239 \\
172 & 4295496758 & ScS & $Fm\bar{3}m$ & 1938.38 & 12.91 & nims.8433 \\
173 & 4296194115 & InTe & $Fm\bar{3}m$ & 1936.95 & 12.40 & nims.7759 \\
174 & 4295419622 & CoSi$_{2}$ & $Fm\bar{3}m$ & 1933.88 & 12.91 & nims.7256 \\
175 & 4295219136 & ErPd & $Pm\bar{3}m$ & 1931.98 & 12.91 & nims.7415 \\
176 & 4296182973 & ZrP & $Fm\bar{3}m$ & 1928.59 & 12.91 & nims.8200 \\
177 & 4295495616 & Ir$_{2}$W$_{2}$ & $Pmma$ & 1922.54 & 13.48 & nims.7812 \\
178 & 4295345309 & PrS & $Fm\bar{3}m$ & 1921.55 & 12.91 & nims.8283 \\
179 & 4296686313 & Cu$_{3}$Pt & $P4/mmm$ & 1918.10 & 12.91 & nims.7334 \\
180 & 4296471121 & Ag$_{3}$Sb & $Pmm2$ & 1917.62 & 13.48 & nims.6594 \\
181 & 4295501701 & TbSe & $R\bar{3}m$ & 1907.93 & 12.91 & nims.8485 \\
182 & 4295219328 & CeC$_{2}$ & $I4/mmm$ & 1902.15 & 12.91 & nims.7160 \\
183 & 4296268098 & Ga$_{3}$Ag$_{6}$ & $P\bar{6}2m$ & 1874.37 & 14.09 & nims.6571 \\
184 & 4295497325 & Cu$_{3}$Au & $Pm\bar{3}m$ & 1869.26 & 15.50 & nims.6812 \\
185 & 4295493997 & LuTl$_{3}$ & $Pm\bar{3}m$ & 1860.66 & 14.76 & nims.7934 \\
186 & 4295424923 & LuAl$_{3}$ & $Pm\bar{3}m$ & 1849.13 & 13.48 & nims.6702 \\
187 & 4295494261 & In$_{2}$Au$_{3}$ & $P\bar{3}m1$ & 1848.88 & 14.09 & nims.6891 \\
188 & 4295494553 & ScNi & $Pm\bar{3}m$ & 1841.45 & 12.91 & nims.8100 \\
189 & 4295219135 & HoPd & $Pm\bar{3}m$ & 1840.09 & 12.91 & nims.7701 \\
190 & 4296580417 & Sb$_{2}$Pt$_{2}$ & $P6_{3}/mmc$ & 1838.33 & 13.48 & nims.8306 \\
191 & 4295424954 & YSe & $Fm\bar{3}m$ & 1830.13 & 12.91 & nims.8488 \\
192 & 4296898611 & TbGe$_{5}$ & $Immm$ & 1823.00 & 14.09 & nims.7625 \\
193 & 4295279714 & TmIn$_{3}$ & $Pm\bar{3}m$ & 1818.51 & 14.09 & nims.7783 \\
194 & 4295217680 & YbIn$_{3}$ & $Pm\bar{3}m$ & 1816.50 & 14.09 & nims.7785 \\
195 & 4296801899 & SrBi$_{3}$ & $Pm\bar{3}m$ & 1813.95 & 13.48 & nims.7138 \\
196 & 4296220350 & BaSn$_{5}$ & $P6/mmm$ & 1811.87 & 14.09 & nims.7048 \\
197 & 4295217785 & Ga$_{4}$Au$_{4}$ & $Pnma$ & 1803.98 & 13.48 & nims.6819 \\
198 & 4295979097 & Ni$_{2}$As$_{2}$ & $P6_{3}/mmc$ & 1803.27 & 13.48 & nims.6763 \\
199 & 4295500673 & Be$_{8}$B$_{2}$ & $P4/nmm$ & 1799.26 & 14.09 & nims.6927 \\
200 & 4295425021 & YbAl$_{3}$ & $Pm\bar{3}m$ & 1794.91 & 13.47 & nims.6726 \\
\end{longtable}
}

\end{document}